\documentclass[aps,pre,reprint,superscriptaddress,amsmath,amssymb,floatfix,longbibliography]{revtex4-2}

\usepackage{mathtools}
\usepackage{bm}
\usepackage{graphicx}
\usepackage{booktabs}
\usepackage{array}
\usepackage{xcolor}
\usepackage{tikz}

\usepackage[colorlinks=true,linkcolor=blue,citecolor=blue,urlcolor=blue]{hyperref}
\usepackage{cleveref}
\usetikzlibrary{arrows.meta,decorations.pathmorphing,decorations.pathreplacing,positioning,fit,backgrounds,calc}

\newcommand{\dd}{\mathrm{d}}
\newcommand{\half}{\tfrac{1}{2}}
\newcommand{\mcJ}{\mathbb{J}}
\newcommand{\mcQ}{\mathbb{Q}}
\def\teta{\tilde{\eta}}
\def\bseta{\boldsymbol{\eta}}
\def\bsteta{\boldsymbol{\tilde \eta}}
\def\vr{\mathbf{r}}
\def\he{\hat{e}_\alpha}
\def\heb{\hat{e}_\beta}
\def\mcq{\mathcal{Q}}
\def\mcj{\mathcal{J}}
\def\mcqa{\mathcal{Q}_\alpha}
\def\mcja{\mathcal{J}_\alpha}
\def\la{\langle}
\def\ra{\rangle}
\def\le{\left}
\def\ri{\right}
\def\chig{\chi_{\rm g}}

\definecolor{partcol}{RGB}{30,30,30}
\definecolor{ringA}{RGB}{40,90,190}
\definecolor{ringB}{RGB}{200,60,40}
\definecolor{hopcol}{RGB}{180,130,20}
\definecolor{hopcol2}{RGB}{110,150,60}
\tikzset{
  particle/.style = {circle, draw=black, thick, fill=partcol, minimum size=4.4mm, inner sep=0},
  hole/.style     = {circle, draw=black, thick, fill=white,   minimum size=4.4mm, inner sep=0},
  ringa/.style    = {circle, draw=ringA, line width=1.1pt, minimum size=6.2mm},
  ringb/.style    = {circle, draw=ringB, dashed, line width=1.1pt, minimum size=6.2mm},
  siteLabel/.style= {font=\scriptsize, text=black!65},
}

\begin{document}

\title{Current fluctuations in the conserved Ising lattice gas}

\author{Animesh Hazra}
\email{ahazra.edu@gmail.com}
\affiliation{Asia Pacific Center for Theoretical Physics, Pohang 37673, Republic of Korea}

\author{Anol Bandyopadhyay}
\affiliation{Department of Physics of Complex Systems, S. N. Bose National Centre for Basic Sciences, Block-JD, Sector III, Salt Lake, Kolkata 700106, India}

\author{Rajit Sen}
\affiliation{Indian Institute of Science Education and Research Kolkata, Mohanpur 741246, India}

\author{Punyabrata Pradhan}
\affiliation{Department of Physics of Complex Systems, S. N. Bose National Centre for Basic Sciences, Block-JD, Sector III, Salt Lake, Kolkata 700106, India}

\begin{abstract}
We study current fluctuations in the equilibrium Ising lattice gas with conserved (Kawasaki) dynamics on a $d$-dimensional hypercubic lattice for arbitrary density $\rho$ and interaction strength $J$. The transport properties are characterized by two density- and interaction-strength-dependent coefficients: The bulk-diffusion coefficient $D(\rho,J)$ and the mobility $\chi(\rho,J)$. We derive a Green-Kubo-like expression for the mobility in terms of a sum of $n$-point correlation functions and identify the leading contributions to the transport coefficients, which involve correlations up to order $n \leq 4d$. In one dimension, we calculate these leading contributions exactly and obtain explicit analytical expressions for the transport coefficients. Although approximate, these expressions show reasonably good agreement with simulations and captures the large-scale transport properties quite well. Interestingly, at the half filling ($\rho =1/2$) and in the limit of zero temperature ($1/|J| \to 0$), the mobility in one dimension vanishes in both attractive and repulsive cases, but it vanishes faster in the former case; the analysis further predicts the dynamic exponent $z=5$ and $z=2$ for attractive and repulsive interaction, respectively.
We also quantify the non-gradient correction to the mobility, which originates from higher-order correlations involving $n=8d$ sites. Finally, we extend the analysis to the two-dimensional Ising lattice gas, where, compared with one dimension, the relative magnitude of the non-gradient correction is larger, particularly near the critical points.

\end{abstract}


\maketitle

\section{Introduction}

Understanding the transport properties of interacting-particle systems \cite{Green1954, Kubo1957} is a central problem in statistical physics \cite{Spohn1991, KipnisLandim1999, Liggett1985}. Among such systems, Ising lattice gases \cite{Ising1925Feb, Onsager1944Feb, LeeYang1952, Macy2024Jul} have long served as a paradigm for exploring how microscopic interactions give rise to collective behavior. Their conceptual simplicity, together with their rich phenomenology, has led to substantial progress in understanding their equilibrium properties and dynamical behavior. In particular, the relaxation dynamics of Ising models with non-conserved (Glauber-type) dynamics \cite{Glauber1963} has been studied extensively, with exact results available for several important cases, notably the one-dimensional Ising model \cite{Brey1996Jan, Krapivsky2010Feb, Liu2014Feb, Priyanka2021Mar, Jindal2024May}. In contrast, the Ising models with \emph{conserved} (Kawasaki-type) dynamics \cite{Kawasaki1966May, Cornell1996Aug, Spirin1999Sep} are considerably more challenging. Despite extensive analytical and numerical investigations \cite{Cordery1981Nov, Cornell1991Dec, Majumdar1994Jul, Corberi2002Jun, Godreche2004Apr}, a complete microscopic characterization of the diffusivity and mobility  remains elusive, even in one dimension; for reviews, see \cite{Brush1967Oct, Cornell1997Feb, HohenbergHalperin1977}.















The microscopic dynamics considered here obeys a conservation law, with the total particle number being fixed. When particle number is the only conserved quantity, the large-scale transport properties of the system are characterized by two density-dependent transport coefficients: The bulk-diffusion coefficient $D(\rho)$ and the mobility $\chi(\rho)$. These coefficients describe complementary aspects of transport. The bulk-diffusion coefficient governs the relaxation of long-wavelength density perturbations through the hydrodynamic equation for the density field $\rho(x,\tau)$ at position $x$ and time $\tau$ \cite{KipnisLandim1999},
\[
\partial_{\tau} \rho = \nabla\cdot[D(\rho)\nabla\rho].
\]
The mobility, on the other hand, characterizes the response of the particle current to a weak external field and determines the strength of its fluctuations. In particular, it sets the scale of the fluctuations of the time-integrated current \cite{Spohn1991, BodineauDerrida2004, Derrida2007, Bertini2015}. Although they characterize different physical processes, the two transport coefficients are not independent in equilibrium and are in fact related through the Einstein relation \cite{katz1984nonequilibrium,  Bertini2015} [see eq. \eqref{eq:einstein}].
Therefore, knowledge of the mobility, together with the static compressibility, determines the bulk-diffusion coefficient, and vice versa.

Calculating the transport coefficients exactly in an interacting-particle system is a formidable task in general, owing to the nontrivial microscopic structure of the dynamics that arises quite generically in interacting lattice gases. More specifically, in a class of models satisfying the \emph{gradient} property, such as the symmetric simple exclusion process (SSEP) \cite{Chou2011Oct}, the zero-range process (ZRP) \cite{Evans2005Apr, Chakraborty2024Nov}, and a broad class of aggregation-fragmentation processes \cite{Hazra2024Aug, Hazra2025Oct}, the instantaneous local current can be expressed as a (discrete) gradient of a local function of the particle configuration. This property considerably simplifies the analysis, allowing the transport coefficients to be calculated directly from equilibrium averages of local observables \cite{Spohn1991, KipnisLandim1999}. By contrast, in \emph{non-gradient} models, such as kinetically constrained models \cite{Toninelli2005Jul}, the instantaneous local current cannot be expressed as a discrete gradient, making the calculation of the transport coefficients considerably more challenging. Although the hydrodynamic limits for some of these models have been established \cite{Varadhan1993, Varadhan1997Dec}, the corresponding transport coefficients are generally characterized by variational formulas \cite{Spohn1991, KipnisLandim1999}, rather than explicit expressions in terms of the density and interaction strength. In particular, the mobility, which characterizes the long-time fluctuations of time-integrated current, involves nontrivial dynamical correlations that make its microscopic characterization especially challenging. Approximate calculations of transport coefficients have been pursued using variational schemes that restrict the optimization to finite classes of trial functions \cite{Arita2017PRE, Arita2018JPA}. However, for the finite-temperature Ising lattice gas, which also belong to the class of nongradient models, a systematic microscopic characterization of the transport coefficients remains limited. This is an interesting problem, given that the Ising lattice gas provides a paradigm for studying phase transitions and collective behavior \cite{Onsager1944Feb, LeeYang1952, Macy2024Jul, Kawasaki1966May}.

In the present work, we investigate current fluctuations  in the Ising lattice gas governed by conserved (Kawasaki) dynamics with Metropolis rates, which satisfy detailed balance with respect to the Boltzmann--Gibbs distribution. We develop a microscopic framework to characterize the transport coefficients, first determining the density- and interaction-strength-dependent mobility and then obtaining the bulk-diffusion coefficient through the Einstein relation. Our primary objective is to quantify the transport coefficients, and their deviations from the gradient estimates, and to identify the microscopic correlations responsible for these deviations. To this end, we derive an exact identity that decomposes the variance of the space-time-integrated total current into two contributions. The first gives a leading contribution to the mobility, denoted by $\chig$, which is expressed entirely in terms of equal-time density correlations involving up to $4d$ sites. The second contribution, $\delta \chi = (\chi-\chig)$, has a dynamical origin and is given by an unequal-time multi-point correlation involving occupation and current variables.

In one dimension, exploiting the exact solvability of the equilibrium Ising lattice gas, we evaluate the leading gradient contribution $\chig$ analytically and obtain a closed-form expression for the mobility. The expression shows reasonably good agreement with simulations. We also evaluate the non-gradient correction $\delta\chi$ numerically and verify its relation to the dynamical occupation-current correlation, thereby establishing a generalized Green--Kubo relation for this system. The correction vanishes for $J=0$, at zero and full occupancy, and in the limit of infinitely strong repulsion, where the dynamics reduces to a gradient model with nearest-neighbour exclusion (NNE). In the latter limit, we obtain exact expressions for both the mobility and the bulk-diffusion coefficient in terms of the next-nearest-neighbor density correlation, complementing earlier work where the bulk-diffusion coefficient was calculated for the NNE model \cite{Krapivsky2013Jun}.

Furthermore, our analysis predicts the low-temperature transport properties of the one-dimensional Ising lattice gas. At half filling and in the zero-temperature limit, the mobility vanishes for both attractive and repulsive interactions, but more rapidly in the attractive case. The bulk-diffusion coefficient, however, behaves very differently in the two cases because the static compressibility also exhibits distinct asymptotic behavior. For attractive interactions, the bulk-diffusion coefficient vanishes as $\xi^{-3}$, where $\xi$ is the correlation length, leading to a dynamical exponent $z=5$. For repulsive interactions, in contrast, it remains finite, corresponding to diffusive scaling with $z=2$. We also extend our analysis to the two-dimensional Ising lattice gas, where the non-gradient correction can be substantial, depending on the interaction strength, and attains its largest magnitude close to the critical points ($|J_c|\simeq 1.7627$ and $\rho=1/2$).

The rest of the paper is organized as follows. In \cref{sec:theory}, we develop a general theoretical framework that relates current fluctuations to the mobility in the conserved Ising lattice gas. In \cref{sec:model}, we define the model and express the leading contribution to the mobility in terms of various multipoint equilibrium density correlations. In \cref{sec:highercorr}, we evaluate the gradient estimate to the mobility in one dimension (\cref{sec:chi_1D}) and two dimensions (\cref{sec:chi_2D}), compare the results with simulations, and systematically characterize the correction to the mobility throughout the density--interaction-strength plane. Finally, we summarize our findings in \cref{sec:summary} with some concluding remarks.

\section{Theory: Current fluctuations and transport coefficients}
\label{sec:theory}

We formulate a theoretical framework for the characterization of the mobility in an ineracting lattice gas on a periodic hypercubic lattice of $V=L^d$ sites. The microscopic dynamics conserves the particle number in the systems and satisfies detailed balance with respect to an equilibrium (Gibbs) measure holds. The specific model of the Ising lattice gas, which is our main interest in this paper, is introduced in \cref{sec:model}.

\subsection{Diffusion current}

Let $\mcqa(\vr,t)$ be the time-integrated bond current, i.e. the net number of particles that have crossed the bond $(\vr,\vr+\he)$ in the positive $\alpha$ direction during $[0,t]$~\cite{Hazra2024Aug,Hazra2025Oct}. If a particle hops from $\vr$ to $\vr+\he$ with rate $c(\vr\to\vr+\he)$, which depends on the microscopic configuration $\eta \equiv \{\eta(\vr)\}$, the bond current evolves in an infinitesimal time $\dd t$ as
\begin{align}\label{eq:current_update}
\mcq_\alpha(\vr, t+\dd t)=
    \begin{cases}
        \textbf{event}         & \textbf{prob.} \\
        \mcq_\alpha(\vr, t)+1 &c(\vr\to\vr+\he)  \dd t, \\
        \mcq_\alpha(\vr, t)-1 &  c(\vr+\he\to \vr)  \dd t, \\
        \mcq_\alpha(\vr, t) & 1-\Sigma_\alpha  \dd t, \\
        \end{cases}
\end{align}
where $\Sigma_\alpha = c(\vr\to\vr+\he)+c(\vr+\he\to \vr)$ is the total transition rate across the bond. The average bond current is then given by
\begin{align}
\label{eq:Jalpha_gen}
    \frac{\dd}{\dd t} \langle \mcq_\alpha(\vr, t) \rangle = \langle \mcja(\vr, t) \rangle, 
\end{align}
where 
\begin{align}\label{eq:j_alpa}
    \mcja(\vr,t)\equiv c(\vr\to \vr+\he) - c(\vr+\he\to \vr).
\end{align}
Here $\mcja$ is the diffusion current. Depending on the rates $c$, $\mcja$ need not be of gradient form; the Ising lattice gas of \cref{sec:model} is a paradigmatic example of a non-gradient model.
In a \textit{gradient-type} model, the diffusion current can be expressed as a (discrete) gradient, $\mcja(\vr) = h_\alpha(\vr)-h_\alpha(\vr+\he)$, for some local function $h_\alpha$~\cite{KipnisLandim1999}.
For such models, the space-integrated diffusion current vanishes identically on the torus. In general we define
\begin{align}\label{eq:JV}
\mcJ_\alpha(t)=\sum_{\vr}\mcja(\vr,t),\qquad
  \mcQ_\alpha(T)=\sum_{\vr}\mcq_\alpha(\vr,T),
\end{align}
the space-integrated diffusion current and the space-time-integrated current along direction $\alpha$, respectively. Note that, for a non-gradient model, $\mcJ_\alpha$ is a fluctuating quantity with zero mean.

\subsection{Variance of space-time-integrated current}
\label{sec:variance}

In the thermodynamic limit, the mobility $\chi(\rho)$ is defined as the scaled steady-state variance of the space-time-integrated current across the entire system over a long time interval $[0,T]$,
\begin{equation}
\label{def-mobi}
\chi(\rho) = \lim_{V, T \to \infty} \frac{\langle \mcQ_\alpha^2(T) \rangle_c}{2VT},
\end{equation}
where the space-time-integrated current is given by
\begin{align}
\mcQ_\alpha (T)=\sum_{\vr} \int_0^T\dd t \frac{\dd\mcqa(\vr,t)}{\dd t}.
\end{align}
Here, $\mcqa(\vr,t)$ denotes the time-integrated current across a bond in the $\alpha$ direction, with $\vr$ specifying its position. On a periodic lattice of $V=L^d$ sites, translational invariance allows us to write
\begin{align}\label{eq:Qtot2}
\langle \mcQ_\alpha^2(T) \rangle_c = V \sum_\vr C^{\mcqa \mcqa}_\vr(T, T),
\end{align}
where 
\begin{align}
 C^{\mcqa\mcqa}_\vr(t, t) &\equiv \langle \mcqa(\mathbf{0}, t) \mcqa(\vr, t) \rangle_c 
 \nonumber \\
 &= \langle \mcqa(\mathbf{0}, t) \mcqa(\vr, t) \rangle - \langle \mcqa(\mathbf{0}, t) \rangle \langle \mcqa(\vr, t) \rangle 
 \nonumber
\end{align} 
is the equal-time correlation function of the time-integrated bond currents along direction $\alpha$. In general, for interacting lattice gases with conserved Markovian dynamics, the time evolution of the equal-time correlation function can be expressed as
\begin{align}
\label{eq:dCQQ}
\partial_t C^{\mcqa \mcqa}_\vr(t, t) = C_\vr^{\mcja \mcqa}(t, t) + C_\vr^{\mcqa \mcja}(t, t) + \Gamma_\vr^{\alpha\alpha},
\end{align}
where ${\cal J}_{\alpha}$ can be identified with the diffusion current involving occupation variables.
By translational invariance, we have $C_\vr^{\mcqa\mcja}(t,t)=C_{-\vr}^{\mcja\mcqa}(t,t)$. Thus, upon summing over $\vr$, the two correlation terms make equal contributions. In the following sections, we derive the explicit time-evolution equation for the conserved Ising lattice gas and obtain the corresponding diffusion current ${\cal J}_{\alpha}(\vr,t)$ in terms of the microscopic particle-hopping rates and multi-point occupation variables.

Furthermore, we have
$\sum_\vr C_\vr^{\mcja\mcqa}(t,t)=\langle\mcJ_\alpha(t)\mcqa(\mathbf{0},t)\rangle_c$.
Therefore, integrating eq.~\eqref{eq:dCQQ} over time and summing over $\vr$, we  obtain the scaled variance of space-time-integrated current,
\begin{align}
\label{eq:Q2_decomp}
\frac{\langle \mcQ_\alpha^2(T) \rangle_c}{2VT} = \frac{1}{T}\int_0^T \dd t \langle \mcJ_\alpha(t) \mcqa(\mathbf{0}, t)\rangle_c +\frac{1}{2}\sum_\vr \Gamma^{\alpha\alpha}_\vr.
\end{align}
For the isotropic models considered here, the mobility is independent of the direction $\alpha$. In the long-time and thermodynamic limits, \cref{eq:Q2_decomp} therefore leads to the decomposition of the mobility into two parts:
\begin{equation}\label{eq:chi_def}
\chi(\rho) = \lim_{V, T \to \infty} \frac{\langle \mcQ_\alpha^2(T) \rangle_c}{2VT}
=\chig+\delta\chi,
\end{equation}
where we define a quantity,
\begin{align}\label{eq:chig_def}
\chig = \frac{1}{2}\sum_\vr\Gamma^{\alpha\alpha}_\vr ,
\end{align}
which is the contribution to the mobility arising from the instantaneous current fluctuations, while the deviation or the correction term,
\begin{align}
\delta \chi (\rho) &= \chi(\rho) - \chig(\rho) \notag\\
&=\lim_{V, T \to \infty} \frac{1}{T} \int_0^T \dd t
\langle \mcJ_\alpha(t) \mcqa(\mathbf 0,t)\rangle_c,
\label{eq:dchi_def}
\end{align}
is a non-gradient contribution to the mobility, expressed in terms of a dynamic correlation involving current and occupation variables. Henceforth, we refer to the quantity $\chig$ as the \emph{gradient contribution} to the mobility, since it gives the exact mobility for gradient models, for which the dynamical correlation term vanishes identically.

Equation~\eqref{eq:dchi_def} can  be viewed as a generalized Green--Kubo relation for the non-gradient correction to the mobility. Although this relation is exact, obtaining an explicit analytical expression for the dynamical correlation directly from the microscopic dynamics is generally difficult. In particular, for the conserved Ising lattice gas, its evaluation involves an infinite hierarchy of coupled multi-point correlation functions arising from the time evolution of the correlations between occupation and current variables. Nevertheless, the correction $\delta \chi$ can be readily evaluated through simulations. 
Indeed, this non-gradient correction as given in the right hand side of eq. \eqref{eq:dchi_def} can be evaluated directly from measurements along individual trajectories in the unperturbed homogeneous steady state, with the statistical average obtained over an ensemble of independent trajectories. Furthermore, as observed in simulations, the ensemble average to calculate $\delta\chi$ converges relatively quickly, providing a reliable and efficient means of quantifying the non-gradient contribution to the mobility. 
As noted above, it vanishes identically for gradient models, which arise as special cases of the Ising lattice gases discussed later.

{\it Hydrodynamics and Einstein relation.}
On large scales, the density field $\rho(\mathbf x,\tau)\equiv\langle\eta(\mathbf r=L\mathbf x,t=L^2\tau)\rangle$ can be shown to obey a nonlinear diffusion equation [see Fig.~\ref{fig:dens_relax_repul} and discussion there],
\begin{align}
\label{eq:diff_ising}
\partial_\tau \rho(\mathbf x,\tau)
= \nabla \cdot \left[D(\rho) \nabla \rho(\mathbf x,\tau)\right],
\end{align}
where the lattice position $\mathbf r$ and Monte Carlo time $t$ are rescaled as $\mathbf x=\mathbf r/L$ and $\tau = t/L^2$ by taking the diffusive scaling limit. As discussed above, in equilibrium the bulk-diffusion coefficient $D(\rho)$ and the mobility $\chi(\rho)$ are related through the Einstein relation (for a rigorous proof, see Ref. \cite{katz1984nonequilibrium}),
\begin{align}
\label{eq:einstein}
D(\rho) = \frac{\chi(\rho)}{\sigma^2(\rho)}.
\end{align}
Here, $\sigma^2(\rho)$ is defined as the spatial integral of the equilibrium density-correlation function,
\begin{align}
\sigma^2(\rho) = \sum_{\mathbf r}
\left[\langle\eta(\mathbf 0)\eta(\mathbf r)\rangle-\rho^2\right],
\end{align}
which, in the thermodynamic limit, corresponds to the variance of the particle number in a subsystem divided by its volume. Notably, $\sigma^2(\rho)$ is related to the thermodynamic compressibility through the static fluctuation-response relation,
\begin{align}
\frac{d\rho}{d\mu} = \sigma^2(\rho),
\end{align}
where $\mu$ denotes the chemical potential measured in units of temperature times the Boltzmann constant.

In the following sections, we focus primarily on characterizing the mobility $\chi(\rho)$. Once the mobility is determined, the bulk-diffusion coefficient follows from the Einstein relation eq. \eqref{eq:einstein}, since the compressibility can be calculated independently from equilibrium static correlations.

\section{Model and microscopic dynamics}
\label{sec:model}

We consider the Ising lattice gas with conserved dynamics on a  $d$-dimensional periodic lattice of volume $V=L^d$. Each site $\vr$ is associated with an occupation variable $\eta(\vr)\in \{0,1\}$, where $\eta(\vr)=1$ indicates that the site $\vr$ is occupied by a particle, while $\eta(\vr)=0$ indicates that it is vacant; we write $\teta(\vr)=1-\eta(\vr)$. The global particle density $\rho=\sum_{\vr}\eta(\vr)/V$ is fixed, so that the total number of particles is conserved, corresponding to Kawasaki dynamics~\cite{Kawasaki1966May} implemented here through the standard Metropolis rates~\cite{Metropolis1953}.
The dynamics proceeds through nearest-neighbour particle hopping: A particle at site $\vr$ attempts to move to a randomly selected nearest-neighbor site $\vr'$, chosen with probability $1/(2d)$, provided that the destination site is empty. The transition rate for this process is given by
\begin{align}
\label{eq:omega_def}
    c(\vr\to\vr')=\frac{1}{2d}\eta(\vr)\bigl[1-\eta(\vr')\bigr]\Phi(\vr\to\vr'),
\end{align}
where $\Phi(\vr\to\vr')$ is the Metropolis acceptance probability,
\begin{align}\label{eq:metro_dD}
  \Phi(\vr\to\vr') = \min\left[1, e^{-\Delta E(\vr\to\vr')}\right].
\end{align}
Here the quantity $\Delta E$ is the change in energy caused by a hopping event and the energy of a microscopic configuration $\{ \eta(\vr) \}$ is given by
\begin{align}
\label{eq:energy}
E[\{\eta(\vr) \}]
=-J\sum_{\langle\vr,\vr'\rangle}
\eta(\vr)\eta(\vr'),
\end{align}
where the sum runs over all nearest-neighbour pairs. Interaction strengths $J> 0$ and $J< 0$ correspond to attractive and repulsive interactions, respectively. The dynamics conserves the total particle number and satisfies detailed balance with respect to the equilibrium Boltzmann-Gibbs distribution $\propto e^{-\beta E(\eta)}$ with the inverse temperature set to $\beta =1$ throughout the manuscript (i.e., the interaction strength is measured in the unit of temperature times the Boltzmann constant).

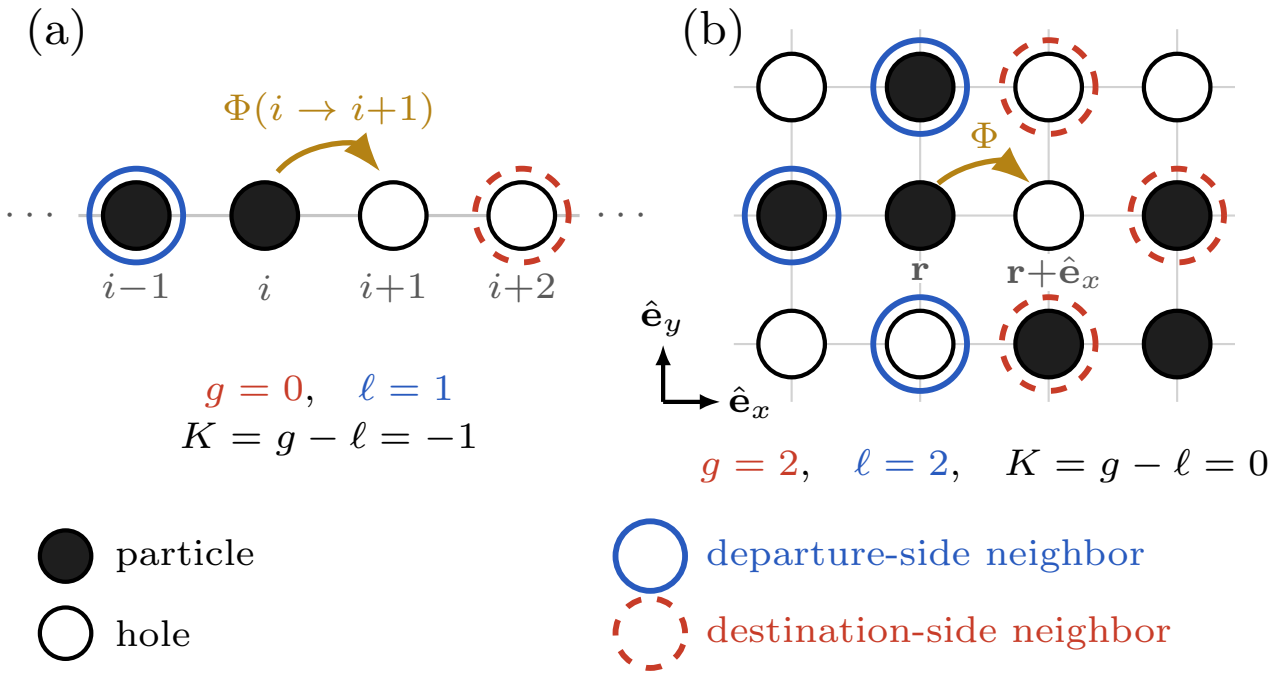
\begin{figure}[t]
\centering
\begin{tikzpicture}[x=8.5mm, y=8.5mm, >={Latex[length=2.6mm]}]
\begin{scope}
  \node[font=\small,anchor=north west] at (-1.0,1.75) {(a)};
  \draw[gray!45, line width=0.6pt] (-0.45,0) -- (3.45,0);
  \node[siteLabel] at (-0.8,0) {$\cdots$};
  \node[siteLabel] at (3.8,0)  {$\cdots$};
  \node[particle] (Sm1) at (0,0) {};
  \node[particle] (S0)  at (1,0) {};
  \node[hole]     (S1)  at (2,0) {};
  \node[hole]     (S2)  at (3,0) {};
  \node[ringa] at (Sm1) {};
  \node[ringb] at (S2)  {};
  \foreach \n/\l in {Sm1/{i{-}1}, S0/{i}, S1/{i{+}1}, S2/{i{+}2}}
    \node[siteLabel] at ($(\n)+(0,-0.56)$) {$\l$};
  \draw[->, hopcol, line width=1.0pt]
        ($(S0)+(0.10,0.34)$) to[bend left=50]
        node[above,font=\scriptsize,text=hopcol] {$\Phi(i\to i{+}1)$}
        ($(S1)+(-0.10,0.34)$);
  \node[font=\scriptsize,align=center] at (1.5,-1.55)
        {{\color{ringB}$g=0$},\quad {\color{ringA}$\ell=1$}\\[1pt] $K=g-\ell=-1$};
\end{scope}
\begin{scope}[shift={(5.1,0)}]
  \node[font=\small,anchor=north west] at (-1.0,1.75) {(b)};
  \foreach \x in {0,...,3} { \draw[gray!35] (\x,-1.45) -- (\x,1.45); }
  \foreach \y in {-1,...,1} { \draw[gray!35] (-0.45,\y) -- (3.45,\y); }
  \node[hole]         at (0,-1) {}; \node[particle] (a) at (0,0) {};  \node[hole] at (0,1) {};
  \node[hole]   (p)   at (1,-1) {}; \node[particle] (r) at (1,0) {};  \node[particle] (q) at (1,1) {};
  \node[particle] (s) at (2,-1) {}; \node[hole]    (rp) at (2,0) {};  \node[hole] (t) at (2,1) {};
  \node[particle]     at (3,-1) {}; \node[particle] (dd) at (3,0) {}; \node[hole] at (3,1) {};
  \node[ringa] at (a) {}; \node[ringa] at (p) {}; \node[ringa] at (q) {};
  \node[ringb] at (dd) {}; \node[ringb] at (s) {}; \node[ringb] at (t) {};
  \node[siteLabel,fill=white,inner sep=0.5pt] at ($(r)+(0,-0.44)$) {$\vr$};
  \node[siteLabel,fill=white,inner sep=0.5pt] at ($(rp)+(0.05,-0.44)$) {$\vr{+}\hat{\mathbf e}_x$};
  \draw[->, hopcol, line width=1.0pt]
        ($(r)+(0.14,0.25)$) to[bend left=40]
        node[above=2pt,font=\scriptsize,text=hopcol,inner sep=0.8pt] {$\Phi$}
        ($(rp)+(-0.14,0.25)$);
  \begin{scope}[shift={(-1.0,-1.45)}]
    \draw[-{Latex[length=1.4mm]}, thick] (0,0) -- (0.45,0) node[right,font=\scriptsize,inner sep=1pt] {$\hat{\mathbf e}_x$};
    \draw[-{Latex[length=1.4mm]}, thick] (0,0) -- (0,0.45) node[above,font=\scriptsize,inner sep=1pt] {$\hat{\mathbf e}_y$};
  \end{scope}
  \node[font=\scriptsize] at (1.5,-1.95)
        {{\color{ringB}$g=2$},\quad {\color{ringA}$\ell=2$},\quad $K=g-\ell=0$};
\end{scope}
\begin{scope}[shift={(-0.55,-2.65)}]
  \node[particle, minimum size=3.4mm] at (0,0) {};
  \node[siteLabel,anchor=west,text=black] at (0.25,0) {particle};
  \node[hole, minimum size=3.4mm] at (0,-0.6) {};
  \node[siteLabel,anchor=west,text=black] at (0.25,-0.6) {hole};
  \node[ringa, minimum size=4.6mm] at (4.55,0) {};
  \node[siteLabel,anchor=west,text=ringA] at (4.85,0) {departure-side neighbor};
  \node[ringb, minimum size=4.6mm] at (4.55,-0.6) {};
  \node[siteLabel,anchor=west,text=ringB] at (4.85,-0.6) {destination-side neighbor};
\end{scope}
\end{tikzpicture}
\caption{{\it Schematic diagram of local configurations during a particle hopping event in the Ising lattice gas.} Panel (a): In one dimension, particle exchange across the bond $(i,i{+}1)$ is controlled by the two outer-neighborhood sites $i{-}1$ (blue ring -- neighbor of the departure site) and $i{+}2$ (red ring -- neighbor of the destination site). For the forward hop $i\to i{+}1$ (arrow), $K=g-\ell=\eta_{i+2}-\eta_{i-1}$; for the reverse hop (not shown), the roles are exchanged and $K\to-K$. Panel (b): In two dimensions, each side of the bond has $2d-1=3$ outer neighbors, so $K=g-\ell\in\{-3,\ldots,3\}$, with $g$ ($\ell$) the number of occupied destination-side (departure-side) neighbors; in the configuration shown, $K=2-2=0$.}
\label{fig:model}
\end{figure}

\subsection{Calculation of energy difference }
\label{sec:current_dD}

In any dimension $d$, the energy change of the hop $\vr\to\vr'$ involves only the neighbors of the departure and destination sites that are \emph{not} shared by the bond:
\begin{align}\label{eq:dE_dD}
\Delta E(\vr\to\vr')
&= E\bigl(\cdots \teta(\vr)\eta(\vr')\cdots\bigr)
 - E\bigl(\cdots \eta(\vr)\teta(\vr')\cdots\bigr) \notag\\
&= -J\biggl[
\sum_{\substack{\vr_1\in\mathrm{NN}(\vr')\\ \vr_1\neq \vr}}\eta(\vr_1)
\notag\\
&\qquad\quad -
\sum_{\substack{\vr_1\in\mathrm{NN}(\vr)\\ \vr_1\neq \vr'}}\eta(\vr_1)
\biggr] \equiv -JK.
\end{align}
Each sum runs over the $2d-1$ neighbors of one end-point site of a bond that are not the other end-point, and $K$ is the neighboring particle-number difference between the destination and departure sites. In one dimension ($d=1$), only a single site appears on each side:
\begin{align}\label{eq:dE_1D}
  \Delta E(\vr\to\vr\pm\he)
  = -J\left[\eta(\vr\pm 2\he)-\eta(\vr\mp\he)\right].
\end{align}
In two dimensions ($d=2$), the hop $\vr\to\vr+\he$ involves three outer neighbors on each side (\Cref{fig:model}b), and we have
\begin{align}\label{eq:K_def}
  K &= \bigl[\eta(\vr+2\he)+\eta(\vr+\he-\heb)
  +\eta(\vr+\he+\heb)\bigr] \notag\\
  &\quad -
 \bigl[\eta(\vr-\he)+\eta(\vr-\heb)
  +\eta(\vr+\heb)\bigr],
\end{align}
where $\beta\neq\alpha$ is the transverse direction. The first bracket counts the particles on the three outer neighbors of the destination site and the second counts those of the departure site. Thus, the acceptance probability is $\Phi=\min(1,e^{JK})$.

\begin{figure*}
    \centering
    \includegraphics[width=\textwidth]{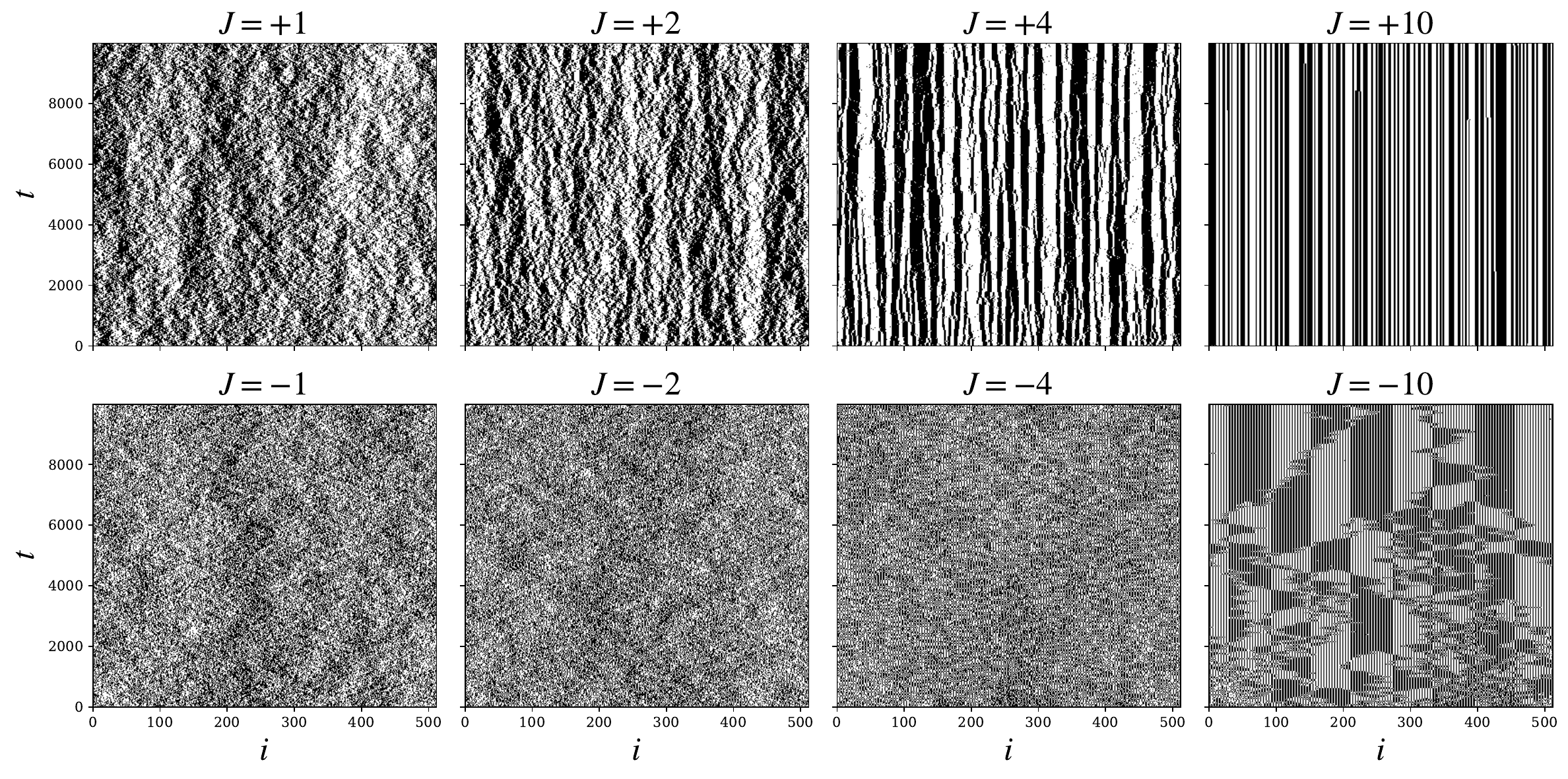}
    \caption{{\it Space--time trajectories of particle configurations in one dimension.} Particles (black) and holes (white) are shown as a function of lattice site $i$ and time $t$. The top row shows attractive (ferromagnetic) interactions with $J=+1,+2,+4$ and $+10$, and the bottom row shows repulsive (antiferromagnetic) interactions with $J=-1,-2,-4$ and $-10$ (left to right). All simulations start from random initial configurations, with $L=512$ and $\rho=1/2$.}
    \label{fig:d1}
\end{figure*}

\begin{figure*}[t]
    \centering
    \includegraphics[width=\textwidth]{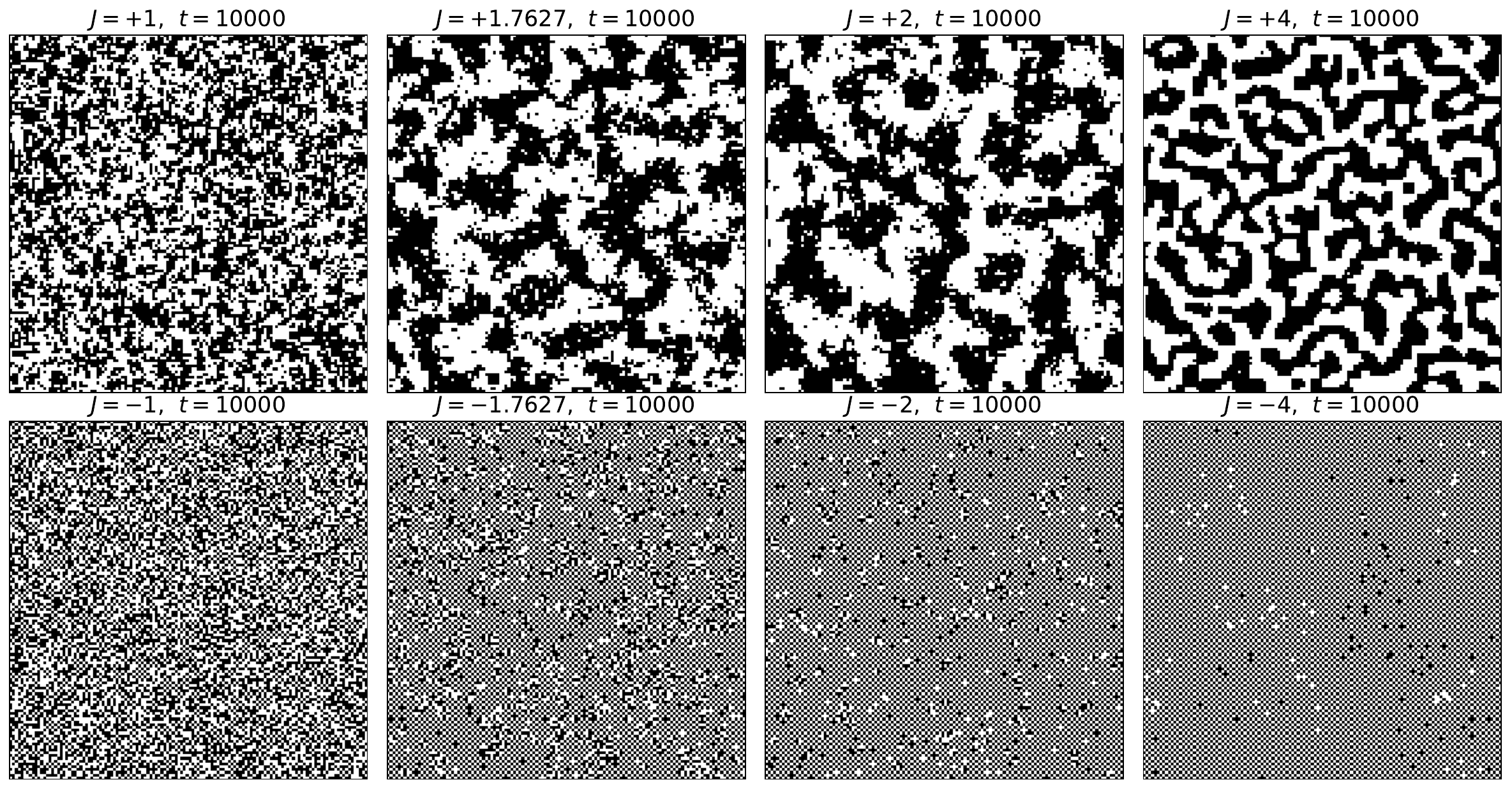}
    \caption{ {\it Typical configurations in the conserved Ising lattice gas in two dimensions.} The microscopic configurations are obtained at $t=10^4$ Monte Carlo time steps, starting from random initial configurations at half-filling ($\rho=1/2$) on a $128\times128$ square lattice. Particles are represented as black and holes as white. Top row: Typical configurations for attractive interactions $J=+1,+J_c,+2,+4$  (left to right). Bottom row: Typical configurations for repulsive interactions $J=-1,-J_c,-2,-4$ (left to right), with the magnitude of the critical interaction strength $J_c = 2 \ln(1+\sqrt2)\simeq1.7627$. Attraction leads to coarsening and consequently particle-rich and hole-rich macroscopic domains, whereas repulsion leads to checkerboard-like sublattice ordering.}
    \label{fig:d2}
\end{figure*}

\Cref{fig:d1,fig:d2} show typical configurations, which are generated in simulations by the Metropolis dynamics from random initial conditions at half filling. These configurations illustrate the characteristic structures that develop for attractive and repulsive interactions and provide the background for our subsequent analysis of the transport coefficients. For attractive interactions ($J>0$), particles and holes form domains that coarsen slowly in time. In two dimensions, macroscopic phase-separated domains emerge for $|J| \gtrsim J_c=2\ln(1+\sqrt{2})\simeq 1.76$, with $J_c$ denoting the magnitude of the critical coupling strength discussed in \cref{sec:chi_2D}. For repulsive interactions ($J<0$), the system develops local alternating (antiferromagnetic) order, which gives rise to checkerboard patterns in two dimensions for $J\lesssim -J_c$. In one dimension, however, no phase transition occurs at any finite $J$; instead, the correlation length grows rapidly with increasing the interaction strength $|J|$, as reflected in the long-lived domains visible in \Cref{fig:d1}.


\subsection{Gradient contribution to the mobility}
\label{sec:local_mobility}

In this section, we calculate the gradient contribution to the mobility, which is related to the source term in eq. \eqref{eq:Q2_decomp}.
The equal-time correlation function of the time-integrated bond currents in the conserved Ising lattice gas,
\[
  C^{\mcqa\mcqa}_\vr(t,t) = \la \mcqa(\mathbf{0}, t)  \mcqa(\vr, t) \ra_c ,
\]
can be calculated from the following microscopic evolution in an infinitesimal time $\dd t$:
\begin{widetext}
\begin{equation}\label{curr-curr_Ising}
    \mcqa(\mathbf{0},t+\dd t)\mcqa(\vr,t+\dd t) =
    \begin{cases}
        \textbf{Event} & \textbf{Probability} \\
        [\mcqa(\mathbf{0}, t )+1]\mcqa({\vr, t})      &   (1 - \delta_{\vr,\mathbf 0})c(\mathbf{0}\to\he) \dd t,\\
        [\mcqa(\mathbf{0}, t) - 1]\mcqa(\vr, t)      &   (1 - \delta_{\vr,\mathbf 0})c(\he \to\mathbf{0}) \dd t,\\
        \mcqa(\mathbf{0}, t)[\mcqa(\vr, t) + 1]      & (1 - \delta_{\vr,\mathbf 0})c(\vr\to\vr+\he) \dd t,\\
        \mcqa(\mathbf{0}, t)[\mcqa(\vr, t) - 1]      & (1 - \delta_{\vr,\mathbf 0})c(\vr+\he\to\vr) \dd t,\\
        [\mcqa(\mathbf{0}, t)+1][\mcqa(\vr, t) + 1]  &   \delta_{\vr,\mathbf 0} c(\mathbf{0}\to\he) \dd t,\\
        [\mcqa(\mathbf{0}, t)-1][\mcqa(\vr, t) - 1]  &   \delta_{\vr,\mathbf 0} c(\he \to\mathbf{0}) \dd t,\\
        \mcqa(\mathbf{0}, t)\mcqa(\vr, t)            &   1-\sum_j p_j \dd t,\\
    \end{cases}
\end{equation}
\end{widetext}
where $\sum_jp_j$ is the total exit rate of the configuration. From these update rules and after performing some algebraic manipulations, we can derive \cref{eq:dCQQ}, with the diffusion current being $\mcja$ as in \cref{eq:j_alpa} and the source term of eq. \eqref{eq:Q2_decomp} -- the microscopic mobility -- being exactly given by
\begin{align}
    \Gamma_\vr^{\alpha\alpha} &= \delta_{\vr, \mathbf 0}  \langle c(\mathbf{0}\to\he) +c(\he \to\mathbf{0}) \rangle \notag\\
    &= 2\delta_{\vr, \mathbf 0}  \langle c(\mathbf{0}\to\he) \rangle. 
    \label{eq:Gamma_Ising}
\end{align}
In the last step, we have used that the forward and backward rates have equal averages in equilibrium (consequence of detailed balance).
The source term is valid for the conserved Ising lattice gas in any dimensions; its explicit form however depends on the geometry and coordination of the neighboring sites through the forward rate.
Now, summing the microscopic mobility $\Gamma_\vr^{\alpha\alpha}$ over $\vr$, \cref{eq:chig_def} gives the gradient contribution to the (macroscopic) mobility,
\begin{align}\label{eq:chig}
    \chig = \langle c(\mathbf{0}\to\he)\rangle.
\end{align}
That is, the gradient contribution of the mobility is simply the mean rate of a hop across a given bond in a given direction.

\section{Mobility as higher-point correlations}
\label{sec:highercorr}

The rate corresponding to the particle hop $\vr\to\vr+\he$, as in \cref{eq:omega_def}, can be written as
\begin{equation}\label{eq:rate_general}
  c(\vr\to\vr+\he)=\frac{1}{2d} 
  \eta(\vr)\bigl[1-\eta(\vr+\he)\bigr] \Phi(K),
\end{equation}
where $K=g-\ell$ is the difference in neighboring particle numbers as given in the square bracket in the right hand side of \cref{eq:dE_dD}.
More specifically, here $g$ is the number of neighboring particles around the destination site among the $2d-1$ outer neighbors of the
destination site $\vr+\he$, and $\ell$ is the neighboring particle number around the departure site among the $2d-1$ outer neighbors of the departure site $\vr$. 
Thus, we have $g,\ell\in\{0,\dots,2d-1\}$ and
$K\in\{-(2d-1),\dots,2d-1\}$.
The average rate therefore depends on the two end-points of the bond, $\mathbf 0$ and $\he$,
and on the $2(2d-1)$ outer neighbors, i.e., we have to calculate correlations involving $n_d$ local space points ($n_d$-point correlations) with
\begin{equation}
  n_d = 2+2(2d-1)=4d.
\end{equation}
Any function of $n_d$ binary variables is a polynomial that is
linear in each variable. The average of such a polynomial is a sum of equal-time
density correlations involving up to $n_d$ sites. So, the gradient contribution to the mobility, $\chig$, contains
correlations of order up to $4d$: Four-point in $d=1$ and eight-point in $d=2$.
The acceptance factor depends on the configuration only through $K$, and thus its
deviation from unity is given by
\begin{equation}
  1-\Phi(K)=
  \begin{cases}
    1-e^{-|J| |K|}, & JK<0,\\[2pt]
    0,               & JK\ge 0 .
  \end{cases}
\end{equation}

\subsection{One dimension: Four-point correlations}
\label{sec:chi_1D}

For $d=1$, the outer neighbors are $\eta_{-1}$ on the departure side and $\eta_{2}$ on the destination side; so we have $K=\eta_2-\eta_{-1}\in\{-1,0,1\}$. For each sign of $J$, only one value of $K$ gives
$\Phi<1$ (see \cref{tab:1d_configs}).
\begin{table}[ht]
\centering
\caption{The four configurations associated with the product $\eta_{-1} \eta_0 \eta_1 \eta_2$ that allow the hop $0\to1$, with acceptance rate $\Phi(K)$. Here $\alpha_{_J}=1-e^{-|J|}$.}
\label{tab:1d_configs}
\begin{tabular}{c c c c}
\hline
$\eta_{-1}\eta_0\eta_1\eta_2$ & $K$ & $\Phi$ ($J>0$) & $\Phi$ ($J<0$)\\
\hline
$0\,1\,0\,0$ & $0$  & $1$          & $1$        \\
$1\,1\,0\,1$ & $0$  & $1$          & $1$          \\
$1\,1\,0\,0$ & $-1$ & $1-\alpha_{_J}$ & $1$           \\
$0\,1\,0\,1$ & $+1$ & $1$          & $1-\alpha_{_J}$  \\
\hline
\end{tabular}
\end{table}
\Cref{eq:chig} therefore gives the gradient contribution to the mobility in terms of higher-point correlations as given below:
\begin{equation}\label{eq:chig_1d}
\begin{gathered}
  \chig=\frac12\Bigl[C^{10}-\alpha_{_J} C_4\Bigr],
  \\
  C_4=
  \begin{cases}
    C^{1100}=\langle \eta_{-1}\eta_0\teta_1\teta_2\rangle, & J>0,\\[2pt]
    C^{0101}=\langle \teta_{-1}\eta_0\teta_1\eta_2\rangle, & J<0 ,
  \end{cases}
\end{gathered}
\end{equation}
where $C^{10}= \langle\eta_0\teta_{1}\rangle$ and $C_4$ are two- and four-point correlations, respectively. Also, in one dimension, the total space-integrated current can be written in terms of four-point operators as
\begin{equation}
  \mcJ=\frac{\alpha_{_J}}{2}\sum_i
  \begin{cases}
    \teta_{i-1}\teta_{i}\eta_{i+1}\eta_{i+2}- \eta_{i-1}\eta_{i}\teta_{i+1}\teta_{i+2}, & J>0,\\
    \eta_{i-1}\teta_{i}\eta_{i+1}\teta_{i+2}- \teta_{i-1}\eta_{i}\teta_{i+1}\eta_{i+2}, & J<0.
  \end{cases}
  \label{eq:JL}
\end{equation}
Using the transfer-matrix method, these correlations can be calculated explicitly in one dimension at any temperature (see Appendix~\ref{sec:correl_1d}):
\begin{align}
    C^{10} &= \rho(1-\rho) \kappa, \qquad C^{0101} = \rho^2(1-\rho)^2 \kappa^3, \notag\\
    C^{1100} &= \rho(1-\rho) \kappa(1-\rho \kappa)[1-(1-\rho) \kappa], \label{eq:crol}
\end{align}
where $\lambda_\pm$ are the eigenvalues of the transfer matrix $\mathbf{T}$ [\cref{eq:transfer_m}] and the quantity $\kappa=(1-\lambda_-/\lambda_+)$, related to the ratio of the eigenvalues, is given below (see Appendix):
\begin{align}
\label{eq:R_rho_j}
    \kappa (\rho, J) \equiv \left( 1-\frac{\lambda_-}{\lambda_+} \right) = \frac{2}{1+\sqrt{1+4\rho(1-\rho)(e^{J}-1)}}.
\end{align}
Using the equilibrium density correlation as in \cref{eq:crol}, the gradient contribution to the mobility  can then be expressed in a compact form,
\begin{equation}
\label{eq:chig_1d_closed}
  \chig(\rho,J)=
  \begin{cases}
    \dfrac12 \rho(1-\rho) \kappa^2,        & J\ge 0,\\[8pt]
    \dfrac12 \rho(1-\rho) \kappa (2-\kappa),   & J \leq 0 .
  \end{cases}
\end{equation}
Notably, the two branches of the mobility coincide at $J=0$, where we have $\kappa=1$.

{\it Compressibility and the bulk-diffusion coefficient.}
The second ingredient is the scaled equilibrium variance of the number of particles in a subsystem, or equivalently, the compressibility, which equals the integrated density correlation function. Writing the correlation function
$c(r) = \langle \eta_0\eta_r \rangle - \rho^2 = \rho(1-\rho)(\lambda_-/\lambda_+)^{|r|}$ and then summing over space, we get
\begin{align}
    \sigma^2(\rho)
    &= \sum_{r=-\infty}^{\infty} \le[ \la\eta_0\eta_r\ra - \rho^2\ri] \notag\\
    &\xrightarrow{L\to\infty} \rho(1-\rho) \le[ 2\sum_{r=0}^{\infty} \le( \frac{\lambda_-}{\lambda_+} \ri)^r -1 \ri].
\end{align}
Evaluating the geometric series in the above equation, we obtain the scaled variance or the compressibility,
\begin{align}\label{eq:sigma2_1d}
    \sigma^2(\rho)
    = \rho(1-\rho) \frac{\lambda_+ + \lambda_-}{\lambda_+ - \lambda_-}
    =\rho(1-\rho)\frac{2-\kappa}{\kappa}.
\end{align}
Combining \cref{eq:chig_1d_closed,eq:sigma2_1d} through the
Einstein relation~\eqref{eq:einstein}, we obtain the bulk-diffusion coefficient
associated with the mobility as in eq. \eqref{eq:chig_1d_closed},
\begin{equation}\label{eq:Drho}
  D_{\rm g}(\rho,J) =
  \begin{cases}
    \dfrac{\kappa^3}{2(2-\kappa)},  & J\ge 0,\\[8pt]
    \dfrac{\kappa^2}{2},       & J\leq 0 .
  \end{cases}
\end{equation}
We mention that \cref{eq:chig_1d_closed,eq:Drho} provide the leading contributions to the transport coefficients within the gradient approximation. For the present non-gradient model, i.e., the Ising lattice gas, the actual mobility has an additional dynamical correction and can be expressed as $\chi=\chig+\delta\chi$. The bulk-diffusion coefficient is then obtained from the Einstein relation, $D=\chi/\sigma^2$, where $\sigma^2$ denotes the static compressibility. We find that the correction $\delta\chi$ is non-positive and relatively small over the parameter range considered. Notably, the gradient contribution $\chig$ provides a quite good approximation to the actual mobility, and the corresponding gradient estimate of the bulk-diffusion coefficient, $D_{\rm g}=\chig/\sigma^2$, closely approximates the actual bulk-diffusion coefficient $D$.

\begin{figure*}
    \centering
    \includegraphics[width=\textwidth]{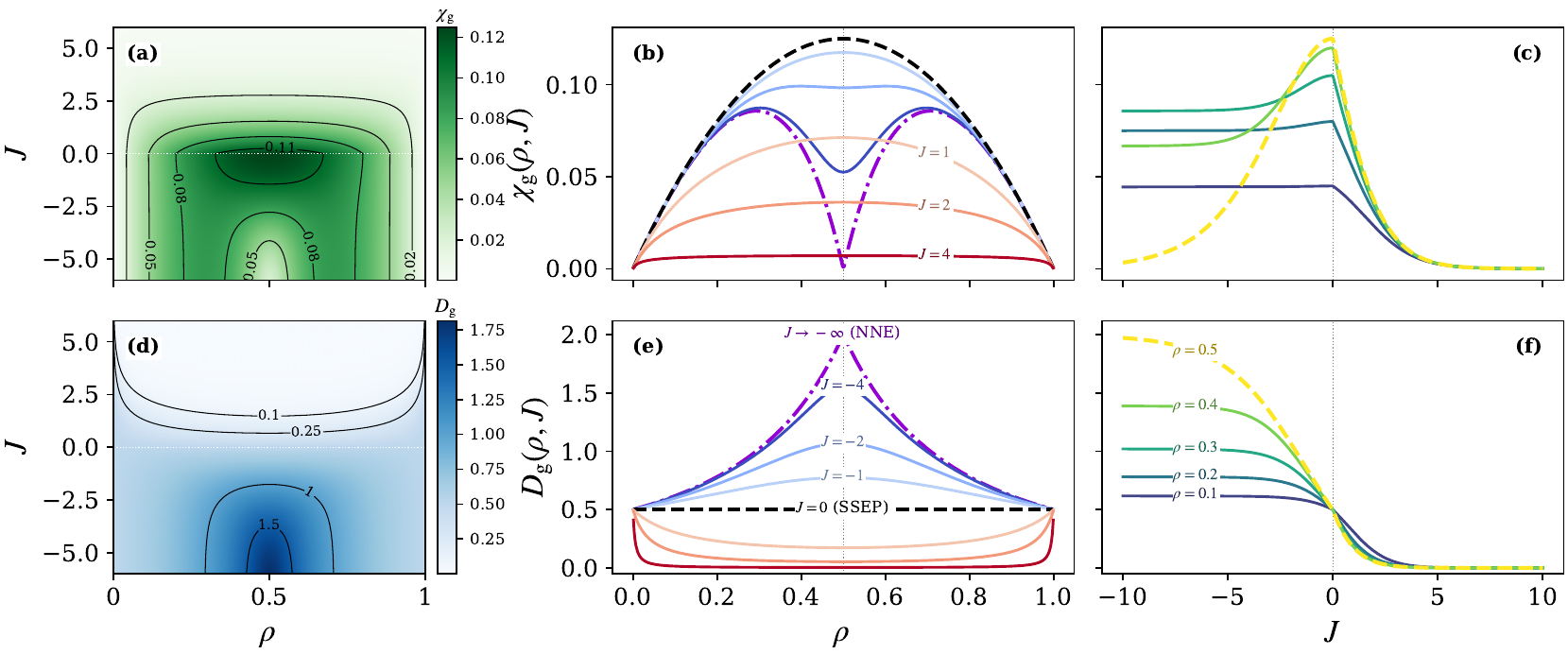}
    \caption{{\it Transport coefficients for the Ising lattice gas in one dimension.} The behavior of the mobility $\chig(\rho,J)$ (top row) and the bulk-diffusion coefficient $D_{\rm g}(\rho,J)$ (bottom row), from the analytical expressions \eqref{eq:chig_1d_closed} and \eqref{eq:Drho} obtained using the gradient approximation (comparison between the approximate and actual mobility is given later in Fig. \ref{fig:chi_1d}). Panels (a) and (d): Heat maps of the approximate mobility (gradient estimate) over the $(\rho,J)$ plane; black lines are contours of constant value and the dotted line marks $J=0$. Panels (b) and (e): Dependence on the density $\rho$ for $J=-4,-2,-1,0,1,2,4$. The dash-dotted line is the nearest-neighbor-exclusion limit $J\to-\infty$ (NNE) and the dashed line the non-interacting case $J=0$ (SSEP). Numbers on the curves in panels (b) and (e) give the value of $J$, and the arrows in (e) point from $J=0$ towards repulsion ($J<0$) and attraction ($J>0$). Panels (c) and (f): Dependence of the mobility on the interaction strength $J$ for $\rho=0.1,0.2,0.3,0.4,0.5$; the values of the mobility for $\rho$ and $1-\rho$ coincide due to the presence of particle-hole symmetry.}
    \label{fig:D_chi_th_1d}
\end{figure*}

\begin{figure*}
    \centering
    \includegraphics[width=\textwidth]{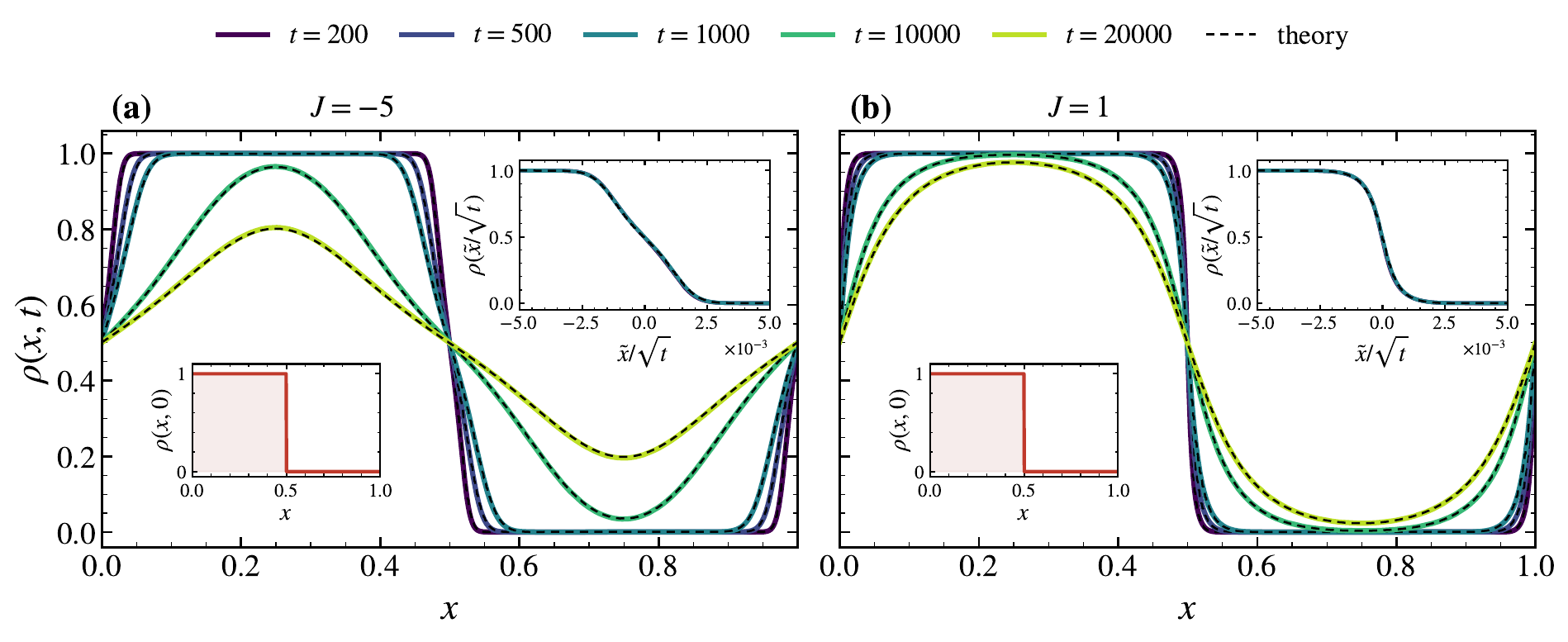}
    \caption{{\it Density relaxation in the Ising lattice gas in one dimension.} We plot local density $\rho(x,t)$ as a function of position $x$ at different times $t=200, 500, 10^3, 10^4$ and $2\times10^4$ for (a) attractive interaction strength $J=-5$ and (b) repulsive interaction strength $J=1$, starting from a step profile (lower-left insets) on a periodic domain. Colored lines -- simulations; dashed lines -- theoretical solution obtained by numerically integrating \cref{eq:diff_ising} with the gradient estimate of the bulk-diffusion coefficient $D_{\rm g}(\rho,J)$; we see an excellent agreement between simulations and theory, implying that the gradient approximation is quite good. Upper-right insets: At long times, we observe a diffusive scaling of the density profiles, all of which collapse when plotted as a function of the scaled position $\tilde x/\sqrt{t}$, with $\tilde x= (x-1/2)$ being relative distance from step position.}
    \label{fig:dens_relax_repul}
\end{figure*}

In \Cref{fig:D_chi_th_1d}, we show the gradient contributions, $\chig$ and $D_{\rm g}$, to the mobility and bulk-diffusion coefficient, respectively, over the $(\rho,J)$ plane. To further check the accuracy of the gradient approximation at the level of the relaxation dynamics, we compare in \Cref{fig:dens_relax_repul} relaxation of the density profiles obtained from simulations with that obtained from the theoretical predictions through numerically integrating the nonlinear diffusion equation \cref{eq:diff_ising}, where we use $D_{\rm g}(\rho,J)$ as the density-dependent bulk-diffusion coefficient. The initial density profiles are taken to be step-like, so that the subsequent evolution probes transport over a range of densities. We find excellent agreement between the simulation results and the theoretical predictions, indicating that the gradient approximation captures the density-relaxation dynamics remarkably well, despite the small non-gradient correction to the mobility.

\subsubsection{Special case 1: Non-interacting limit}

In the non-interacting limit, we have $J=0$, $\alpha_{_J}=0$ and $\kappa=1$, and consequently the model reduces to the symmetric simple exclusion process (SSEP). In this limit, \cref{eq:chig_1d_closed,eq:Drho} recover the exact expressions for the mobility and bulk-diffusion coefficient:
\begin{align}
\chi &= \frac{1}{2}C^{10}
=\frac{1}{2}\rho(1-\rho),
\\
\qquad
D &= \frac{1}{2}.
\end{align}
Since the SSEP is a gradient model, the non-gradient correction vanishes identically, $\delta\chi=0$. Thus, the leading contributions obtained within the gradient approximation are exact in this limit.

\subsubsection{Special case 2: Nearest-neighbor exclusion (NNE) }
\label{sec:nne}

We next consider the opposite limit of infinitely strong repulsion, $J\to-\infty$, for which $\alpha_{J} \to 1$. For $\rho<1/2$, the equilibrium measure is then supported on configurations with no occupied nearest-neighbor pairs, $\eta_i\eta_{i+1}=0$. The resulting dynamics describes a lattice gas with nearest-neighbor exclusion (NNE). A particle hop that would create a nearest-neighbor particle pair ($K=+1$) is then suppressed, since its rate contains the factor $\Phi=e^J \to 0$, whereas all other allowed hops occur with $\Phi=1$. The transition rates therefore reduce to
\begin{equation}
\label{eq:rates_nne}
c(i \to i+1) = \frac12 \eta_i \bar\eta_{i+1} \bar\eta_{i+2},
\quad
c(i+1\to i)=\frac12\eta_{i+1}\bar\eta_i\bar\eta_{i-1},
\end{equation}
where we denote $\bar \eta_i = (1-\eta_i)$.

{\it Gradient property.}
Using the NNE constraint, $\eta_i\eta_{i+1}=0$, the diffusion current across the bond $(i,i+1)$ can be written as a discrete gradient of a function,
\begin{equation}
\label{eq:J_nne}
\mcj_i
=\frac12\bigl[\eta_i(1-\eta_{i+2})
-\eta_{i+1}(1-\eta_{i-1})\bigr]
= (g_i-g_{i+1}),
\end{equation}
where the function $g_i=\frac12\bigl(\eta_i+\eta_{i-1}\eta_{i+1}\bigr).$ Thus, remarkably, the NNE model is a gradient model, even though the Ising lattice gas is nongradient for any finite $J\neq0$. In particular, on a periodic ring, the space-integrated diffusion current $\mcJ=\sum_i\mcj_i$ vanishes identically. Consequently, the dynamical correction to the mobility vanishes, $\delta\chi=0$, and the mobility obtained from the instantaneous current-noise contribution is exact.
Using \cref{eq:chig,eq:rates_nne}, we obtain the mobility $\chi=\chig$ with the gradient estimate $\chig$ is exact:
\begin{align}
\label{eq:chi_nne_corr}
\chig
&=\frac12\langle\eta_0\bar\eta_1\bar\eta_2\rangle
=\frac12\bigl[\rho-\langle\eta_0\eta_2\rangle\bigr]
\nonumber\\
&=\frac12\bigl[\rho(1-\rho)-c(2)\bigr],
\end{align}
where we have used $\langle\eta_0\eta_1\rangle=0$ and defined the two-point density correlation function as
$c(r)=\langle\eta_0\eta_r\rangle-\rho^2$.
The gradient property also allows us to obtain the bulk-diffusion coefficient directly from the microscopic current. In particular, the average current in the presence of a slowly varying density profile obeys Fick's law,
\begin{align}
\langle \mcj \rangle
= - \partial_x\langle g \rangle
= - D(\rho) \partial_x\rho,
\end{align}
leading to the exact bulk-diffusion coefficient,
\begin{equation}\label{eq:D_nne_corr}
D(\rho)=\frac{\dd\langle g\rangle}{\dd\rho}
=\frac12\left[
1+\frac{\dd\langle\eta_0\eta_2\rangle}{\dd\rho}
\right].
\end{equation}
Therefore, in the NNE limit, both the transport coefficients are determined exactly by a single static quantity, the next-nearest-neighbor density correlation $c(2)= \langle\eta_0\eta_2\rangle-\rho^2$.

The two-point static density correlation function $c(r)$ for the NNE lattice gas can be obtained by an exact counting of the allowed equilibrium configurations. The result for a ring of $L$ sites containing $N$ particles is given in \cref{app:nne}, \cref{eq:cr_1dNNE}. In the thermodynamic limit, for $\rho<1/2$, the correlation function reduces to
\begin{equation}
\label{eq:cr_nne_inf}
\begin{gathered}
c(r)=\rho(1-\rho)
\left(-\frac{\rho}{1-\rho}\right)^{|r|},
\\
c(2) = \langle\eta_0\eta_2\rangle
=\frac{\rho^2}{1-\rho}.
\end{gathered}
\end{equation}
This result also follows from the transfer-matrix expression for the density correlation function $c(r) = \rho(1-\rho)(1-\kappa)^{|r|}$ in the limit $J \to -\infty$, where $\kappa = 2/(1+|1-2\rho|)$, and hence we have  $(1-\kappa) = - \rho/(1-\rho)$ for $\rho<1/2$. Then, the compressibility is given by
\begin{align}\label{eq:sigma}
    \sigma^2= \sum_{r=-\infty}^\infty c(r)=\begin{cases}
        \rho(1-\rho)(1-2\rho), & 0<\rho<\frac12,\\[8pt]
        \rho(1-\rho)(2\rho-1), & \frac12<\rho<1,
    \end{cases}.
\end{align}
The second branch follows from particle--hole symmetry.

{\it Transport coefficients.} The above expressions lead to the exact transport coefficients in the infinitely repulsive limit. To this end, we insert \cref{eq:cr_nne_inf} into \cref{eq:chi_nne_corr,eq:D_nne_corr}, use particle-hole symmetry for $\rho > 1/2$ and  obtain the exact analytic expressions of the mobility and the bulk-diffusion coefficient, respectively, 
\begin{align}
\label{eq:chi_NNE}
    \chi(\rho)=
    \begin{cases}
        \dfrac{\rho(1-2\rho)}{2(1-\rho)}, & 0<\rho<\frac12,\\[8pt]
        \dfrac{(1-\rho)(2\rho-1)}{2\rho}, & \frac12<\rho<1,
    \end{cases}
\end{align}
and 
\begin{align}\label{eq:D_NNE}
    D(\rho) =
    \begin{cases}
        \half(1-\rho)^{-2},   &   0 < \rho < \half, \\[4pt]
        \half\rho^{-2},       &   \half < \rho < 1 .
    \end{cases}
\end{align}
We emphasize that the derivation of the mobility as a function of $\rho$ and $J$ for the NNE model is exact and new, whereas the expression for the bulk-diffusion coefficient was previously obtained in Ref.~\cite{Krapivsky2013Jun}.

Interestingly, both the transport coefficients can be recovered from the general expressions obtained in Eqs. \eqref{eq:chig_1d_closed} and \eqref{eq:Drho} by taking the infinitely repulsive limit $J\to-\infty$. Furthermore, it is straightforward to verify that the compressibility $\sigma^2$, mobility $\chi$, and bulk-diffusion coefficient $D$, given respectively by Eqs. \eqref{eq:sigma}, \eqref{eq:chi_NNE}, and \eqref{eq:D_NNE}, satisfy the Einstein relation in Eq. \eqref{eq:einstein}. Thus, the above analysis provides an explicit verification of the Einstein relation for the one-dimensional Ising lattice gas in the infinitely repulsive limit (the NNE model), based on independent calculations of the two transport coefficients and the compressibility.

An interesting feature of the NNE limit is that it clearly demonstrates the qualitatively distinct behavior of the two transport coefficients at half filling. The mobility $\chi$ vanishes at $\rho=1/2$, reflecting the complete dynamical arrest of the system in the alternating, jammed configuration. In contrast, the bulk-diffusion coefficient $D$ remains finite, including at half filling, and throughout the density range. This distinction highlights that a vanishing mobility does not necessarily imply a vanishing collective diffusion coefficient: The latter also depends on the static compressibility through the Einstein relation.

\begin{figure*}[t]
    \centering
    \includegraphics[width=\textwidth]{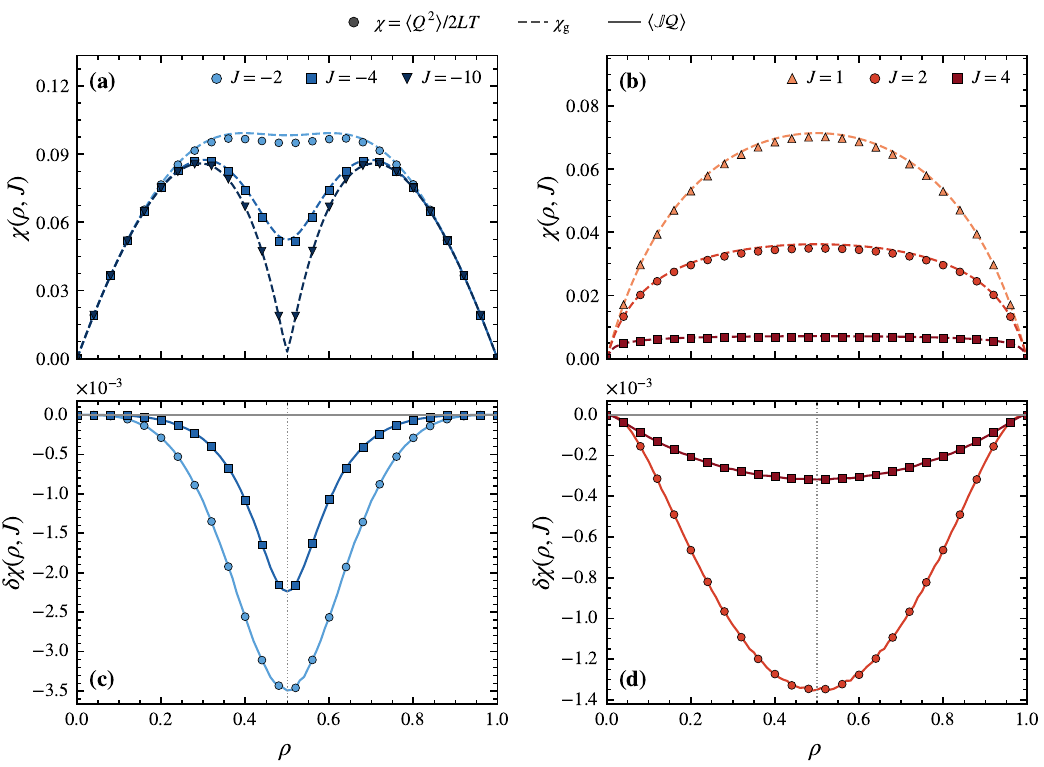}
\caption{\textit{Comparison between the approximate and actual mobility in one dimension}.
Panels (a) and (c): The mobility $\chi(\rho)$ as a function of density for repulsive interactions ($J=-2,-4,-10$, blue) and attractive interactions ($J=1,2,4$, red).
Symbols are the simulated mobility,
$\chi=\langle \mcQ^{2}\rangle/(2LT)$, obtained from the scaled variance of the time-integrated total current across the entire system.
Solid lines of the same color are the approximate mobility $\chig(\rho, J)$, the mean hopping rate across a single bond [\cref{eq:chig,eq:chig_1d}].
Panels (b) and (d): The deviation $\delta\chi(\rho,J)=\chi-\chig$ (points) and the dynamic correlation between the space-integrated diffusion current and the time-integrated current (solid line) are obtained from simulations, for (b) repulsive ($J=-2,-4$) and (d) attractive ($J=2,4$) interactions.
In all cases $\delta\chi\leq 0$: The gradient estimate of the mobility gives an upper bound on the actual mobility.}
    \label{fig:chi_1d}
\end{figure*}

In \Cref{fig:chi_1d}, we plot the approximate (gradient contribution) and actual mobilities for the one-dimensional Ising lattice gas. The actual mobility is obtained from simulations by calculating the variance of the space-time-integrated current in the entire system [the left hand side of eq. \eqref{eq:Q2_decomp}]. We also plot the non-gradient correction $\delta \chi$, calculated independently in the following two ways: (i) From the difference $(\chi-\chig)$ and (ii) from the correlation between the space-integrated diffusion current and the time-integrated bond current [see \cref{eq:dchi_def}]. The two estimates agree remarkably well, thereby providing a direct numerical verification of the expression for the non-gradient correction given in Eq.~\eqref{eq:dchi_def}. Interestingly, $\delta\chi$ vanishes in both the strong-attraction ($J\to+\infty$) and strong-repulsion ($J\to-\infty$) limits.

\subsection{Asymptotic behavior at small temperature $1/J \to 0$.}

Having established the general expressions for the transport coefficients and their limiting behavior in the NNE model, we now discuss the predictions of the theory in the low-temperature regime of the one-dimensional conserved Ising lattice gas. Since this system does not exhibit a phase transition at any finite temperature (equivalently, at finite interaction strength $J$), it is particularly interesting to investigate the asymptotic behavior of the correlation functions and transport coefficients in the zero-temperature limit. To this end, we consider the limit $1/J\to 0^+$ and $0^-$, corresponding to infinitely strong attractive ($J\to+\infty$) and repulsive ($J\to-\infty$) interactions, respectively, at half-filling ($\rho=1/2$).

To investigate the zero-temperature asymptotics at half filling, we first obtain the density as a function of the chemical potential $\mu$ and interaction strength $J$ using the transfer-matrix method (see Appendix for details):
\begin{equation}\label{eq:rho_mu}
\rho(\mu,J) = \half \left[ 1 + \frac{e^{J/2}\sinh \left( \frac{J+\mu}{2} \right) }{\sqrt{1+e^{J} \sinh^2 \left( \frac{J+\mu}{2} \right)}}\right].
\end{equation}
At half filling, we have $\rho=1/2$ and the chemical potential is given by $\mu=-J$. Substituting this condition into the transfer-matrix eigenvalues, we obtain
\begin{align}
\lambda_{\pm} &= 1 \pm \sqrt{\alpha_{_J}}, 
\\
\frac{\lambda_-}{\lambda_+} &\equiv (1-\kappa)
= \frac{1-\sqrt{\alpha_{_J}}}{1+\sqrt{\alpha_{_J}}}
\simeq 1-2\sqrt{\alpha_{_J}}+{\cal O}(\alpha_{_J}),
\\
\kappa &\equiv \left(1-\frac{\lambda_-}{\lambda_+} \right)
\simeq 2\sqrt{\alpha_{_J}}+{\cal O}(\alpha_{_J}),
\end{align}
where we have introduced the parameter $\alpha_{_J}=e^{-|J|}$. In the zero-temperature limit, $|J|\to\infty$, this parameter vanishes, and hence $\kappa\to0$. As will become clear below, $\alpha_{_J}$ provides a convenient small parameter for developing asymptotic expansions of the correlation functions and transport coefficients in the two limits, $1/J\to0^+$ and $1/J\to0^-$.

\subsubsection{Attractive interaction ($J>0$)}

We first consider the attractive interaction ($J>0$) at half-filling. Using the asymptotic expressions obtained above in terms of the small parameter $\alpha_{_J}=e^{-|J|}$, we find that the bulk-diffusion coefficient within the gradient approximation takes the following form,
\begin{align}
D_{\rm g}(J,\rho=1/2)
&=\frac{\kappa^2}{2(2-\kappa)}
\left[1-\frac{(1-\alpha_{_J})}{4}(2-\kappa)^2\right]
\notag\\
&=\frac{\alpha_{_J}}{1+\sqrt{\alpha_{_J}}}
\left[1-\frac{1-\sqrt{\alpha_{_J}}}{1+\sqrt{\alpha_{_J}}}\right]
\simeq 2\alpha_{_J}^{3/2},
\end{align}
to leading order in $\alpha_{_J}$. On the other hand, the correlation length, which is determined by the ratio of the two transfer-matrix eigenvalues, is given by
\begin{equation}
\xi(J,\rho=1/2)
\sim \left|\ln\left(\frac{\lambda_-}{\lambda_+}\right)\right|^{-1}
=|\ln(1-\kappa)|^{-1}
\simeq \frac{1}{2\sqrt{\alpha_{_J}}}.
\end{equation}
Combining these asymptotic expressions, we obtain
\begin{equation}
D_{\rm g}\sim \xi^{-3}.
\end{equation}
Consequently, the relaxation time, estimated from the diffusive relaxation scale $\mathcal{T}_{\rm rel}\sim \xi^2/D_{\rm g}$, scales as
\begin{equation}
\mathcal{T}_{\rm rel}\sim \xi^z
\sim \frac{\xi^2}{D_{\rm g}}
\sim \xi^5,
\end{equation}
leading to the dynamical exponent $z=5$. Thus, the system exhibits strongly suppressed, subdiffusive relaxation (or critical slowing down) as it approaches the zero-temperature limit, $1/J\to 0^+$.

The asymptotic behavior of the static compressibility and mobility further characterizes this limit. In particular, the compressibility, which is given by the spatially integrated density correlation function, diverges as
\begin{equation}
\sigma^2(J,\rho=1/2)
\simeq \frac{1}{4\sqrt{\alpha_{_J}}}
\sim \xi,
\end{equation}
whereas the mobility vanishes as
\begin{equation}
\chi(J,\rho=1/2)
\simeq \frac{\alpha_{_J}}{2}
\sim \frac{1}{\xi^2}.
\end{equation}
The divergence of the compressibility reflects the increasingly large density fluctuations associated with the formation of macroscopic particle-rich and particle-poor domains, while the vanishing mobility signals the suppression of particle transport in the zero-temperature limit.

\subsubsection{Repulsive interaction ($J<0$)}

We next consider the repulsive interaction ($J<0$), for which the zero-temperature state at half-filling approaches an alternating, staggered configuration. Following an analogous analysis, we obtain the asymptotic behaviour of the compressibility and mobility, respectively, as
\begin{align}
\sigma^2(J,\rho=1/2)
&\simeq \frac{\sqrt{\alpha_{_J}}}{4}
\sim \frac{1}{\xi},\\
\chi_g(J,\rho=1/2)
&\simeq \frac{\sqrt{\alpha_{_J}}}{2}
\sim \frac{1}{\xi}.
\end{align}
In contrast to the attractive case, both quantities vanish as the correlation length diverges. Using the Einstein relation, we therefore obtain a finite bulk-diffusion coefficient in the zero-temperature limit:
\begin{equation}
D_g(J,\rho=1/2)\simeq 2.
\end{equation}
Thus, unlike the attractive case, the bulk-diffusion coefficient remains finite even as the system approaches its perfectly ordered, alternating configuration. The corresponding relaxation time scales as
\begin{equation}
\mathcal{T}_{\rm rel}\sim \xi^z
\sim \frac{\xi^2}{D_g}
\sim \xi^2,
\end{equation}
giving the dynamical exponent $z=2$, characteristic of normal diffusive relaxation.

The above results reveal a striking contrast between attractive and repulsive interactions in the zero-temperature limit at half filling. Although the mobility vanishes in both cases, its asymptotic decay is qualitatively different: The mobility varies as $\xi^{-2}$ for attractive interactions, compared with that varying as $\xi^{-1}$ for repulsive interactions. More importantly, the bulk-diffusion coefficient exhibits fundamentally different behavior in the two limits. It vanishes as $\xi^{-3}$ for attractive interactions, leading to the anomalous dynamical exponent $z=5$, whereas it approaches a nonzero constant for repulsive interactions, resulting in ordinary diffusive relaxation with $z=2$. These contrasting dynamical behaviors underscore the distinct roles played by static density fluctuations and microscopic transport in the two zero-temperature limits.

\subsection{Two dimensions: Eight-point correlations}
\label{sec:chi_2D}

For spatial dimension $d=2$ and a hop along $\he$ (i.e. $\vr\to \vr+\he)$, with transverse direction $\heb$, the outer neighbours are (\cref{fig:model}b) as follows:
\begin{align}
  &\text{outer neighbors of the departure site:} \notag\\
  &\qquad \vr-\he,\;\; \vr+\heb,\;\; \vr-\heb,\\
  &\text{outer neighbors of the destination site:} \notag\\
  &\qquad \vr+2\he,\;\; \vr+\he+\heb,\;\; \vr+\he-\heb .
\end{align}
Together with the bond itself these form an eight-site stencil: Four sites in
a row along $\he$, plus the two sites above and two below the bond. With
$g,\ell\in\{0,1,2,3\}$, the difference takes seven values,
$K=g-l\in\{-3,\dots,3\}$. The number of neighbour configurations with a given $K$ is
$\sum_{g-\ell=K}\binom{3}{g}\binom{3}{\ell}=\binom{6}{3+K}$, as listed in \cref{tab:2d_K}.

\begin{table}
\centering
\caption{Rate classes of the 2D hop $\vr\to\vr+\he$. Column 2 gives the number of
the $2^6=64$ outer-neighbour configurations with imbalance $K$. The acceptance
$\Phi=\min(1,e^{JK})$ differs from $1$ only for $JK<0$.}
\label{tab:2d_K}
\begin{tabular}{c c c c}
\hline
$K=g-\ell$ & \# configs & $\Phi$ ($J>0$) & $\Phi$ ($J<0$)  \\
\hline
$-3$ & 1  & $e^{-3J}$ & $1$  \\
$-2$ & 6  & $e^{-2J}$ & $1$ \\
$-1$ & 15 & $e^{-J}$  & $1$  \\
$\phantom{-}0$ & 20 & $1$ & $1$\\
$+1$ & 15 & $1$ & $e^{-|J|}$   \\
$+2$ & 6  & $1$ & $e^{-2|J|}$  \\
$+3$ & 1  & $1$ & $e^{-3|J|}$  \\
\hline
\end{tabular}
\end{table}
Define the following eight-point correlations
\begin{align}\label{eq:C8_2D}
  C_8^{(n)} = \Big\langle \eta(\vr) \teta(\vr+\he) 
    \delta_{K, \mp n}\Big\rangle, \qquad n=1,2,3,
\end{align}
with $K=-n$ for $J>0$ (the hop breaks $n$ net bonds) and $K=+n$ for $J<0$ (the hop
creates $n$ net bonds). For example, for $J>0$ and $n=1$,
\begin{multline}
  C_8^{(1)} = \Big\langle \eta(\vr) \teta(\vr+\he)\;
    \delta\Big[\\
    \underbrace{\eta(\vr-\he)+\eta(\vr+\heb)+\eta(\vr-\heb)}_{\ell}\\
         -\underbrace{\bigl(\eta(\vr+2\he)+\eta(\vr+\he+\heb)+\eta(\vr+\he-\heb)\bigr)}_{g}, 1\Big]
   \Big\rangle ,
\end{multline}
and similarly for $n=2, 3$. Writing the Kronecker delta as a polynomial in the
six neighbor occupations, linear in each, shows that each $C_8^{(n)}$ is a sum of
equal-time correlations of up to eight sites. Using \Cref{tab:2d_K} into \cref{eq:chig}, the gradient contribution to the mobility in two dimensions is given by the following formula,
\begin{equation}\label{eq:chig_2d}
  \chig
     =\frac14\Bigl[ C^{10}
     -\alpha_{_J}^{(1)}C_8^{(1)}-\alpha_{_J}^{(2)}C_8^{(2)}-\alpha_{_J}^{(3)}C_8^{(3)}\Bigr],
\end{equation}
where $\alpha_{_J}^{(n)} = 1-e^{-n|J|}$. We use the above equation to numerically calculate the gradient contribution for the conserved Ising lattice gas on a square lattice. Comparison with the one-dimensional result as in eq. \eqref{eq:chig_1d} shows a general
pattern. At each suppression level $n$, a net outer-neighborhood particle-number difference between the two sides of the bond contributes its own correction
$\alpha_{_J}^{(n)}C^{(n)}$. So, in $d$ dimensions, we have $|K|\leq 2d-1$, and there are $2d-1$ such higher-order correlations ($4d$ point) to be evaluated, and we can write
\begin{align}
\label{eq:chi_dD}
  \chig(\rho,J) = \frac{1}{2d}\Bigl[
    C^{10}
    - \sum_{n=1}^{2d-1}\alpha_{_J}^{(n)} C_{4d}^{(n)}
  \Bigr],
\end{align}
where $C_{4d}^{(n)}=\la\eta(\vr)\teta(\vr+\he) \delta_{K,\mp n}\ra$ is the $4d$-point generalization of \cref{eq:C8_2D}; putting $d=1$ gives \cref{eq:chig_1d} with $C_4^{(1)}=C_4$ and $\alpha_{_J}^{(1)}=\alpha_{_J}$.
Unlike in one dimension, the correlations $C_8^{(n)}$ are not known analytically for arbitrary density and finite $J$, and we calculate them in simulations.

{\it The correction $\delta \chi$ in two dimensions.}
For the backward hop $\vr+\he\to\vr$, the gain and loss sides exchange roles, and so $K \to -K$. The space-integrated current along $\he$ is then given by
\begin{align}\label{eq:Jnet_2D}
  \mcJ_\alpha(t)
  &= \sum_\vr\left[c(\vr\to\vr+\he)-c(\vr+\he\to\vr)\right] \notag\\
  &= \frac{1}{2d}\sum_\vr\Big[\eta(\vr)\teta(\vr+\he) \Phi(K_\vr) \notag\\
  &\qquad\qquad\quad -\teta(\vr)\eta(\vr+\he) \Phi(-K_\vr)\Big] \notag\\
  &= \frac{1}{2d}\sum_{n=1}^{2d-1}\alpha_{_J}^{(n)}
    \sum_\vr\Big[B^{(n)}_\vr(t)-A^{(n)}_\vr(t)\Big],
\end{align}
where, for $J>0$,
$A^{(n)}_\vr=\eta(\vr)\teta(\vr+\he)\delta_{K_\vr,-n}$ is a forward hop that breaks
$n$ bonds and $B^{(n)}_\vr=\teta(\vr)\eta(\vr+\he)\delta_{K_\vr,+n}$ is a backward
hop that breaks $n$ bonds. For $J<0$, the signs of $n$ in both Kronecker deltas
are reversed. The unsuppressed parts cancel because
$\sum_\vr[\eta(\vr)\teta(\vr+\he)-\teta(\vr)\eta(\vr+\he)]
=\sum_\vr[\eta(\vr)-\eta(\vr+\he)]=0$ on a periodic lattice. In $d=1$,
\cref{eq:Jnet_2D} reduces to \cref{eq:JL}.
The non-gradient correction follows from \cref{eq:dchi_def},
\begin{align}
  \delta\chi
  &= \frac{1}{d}\sum_{\alpha=1}^{d}\Big\langle\mcJ_\alpha(t)\mcqa(\mathbf{0},t)\Big\rangle_{t} \notag\\
  &= \frac{1}{2d}\sum_{n=1}^{2d-1}\alpha_{_J}^{(n)}
    \sum_\vr
    \Big\langle\Big[B^{(n)}_\vr(t)-A^{(n)}_\vr(t)\Big]
    \mcqa(\mathbf{0},t)\Big\rangle_{t},
    \label{eq:dchi_2D}
\end{align}
where $\mcqa(\mathbf 0,t)$ is the time-integrated current through a single bond and $\langle \cdots \rangle_t = T^{-1} \int_0^T \dd t\langle \cdots \rangle$ represents the average of the time integral over ensemble of trajectories. \Cref{eq:dchi_2D} is the two-dimensional counterpart of the current--current correlation on a $d$-dimensional hypercubic lattice and its right hand side can be measured in simulations. In two dimensions, since the autocorrelation of $\mcJ_\alpha$ involves two eight-point correlations of densities, $\delta\chi$ is governed by a
sixteen-point density correlation. For a gradient-type model, $\mcJ_\alpha$ would vanish identically and so would the non-gradient correction $\delta \chi$. A non-zero correction $\delta \chi$ therefore directly quantifies the non-gradient character of the microscopic dynamics.

\begin{figure*}[t]
    \centering
    \includegraphics[width=\textwidth]{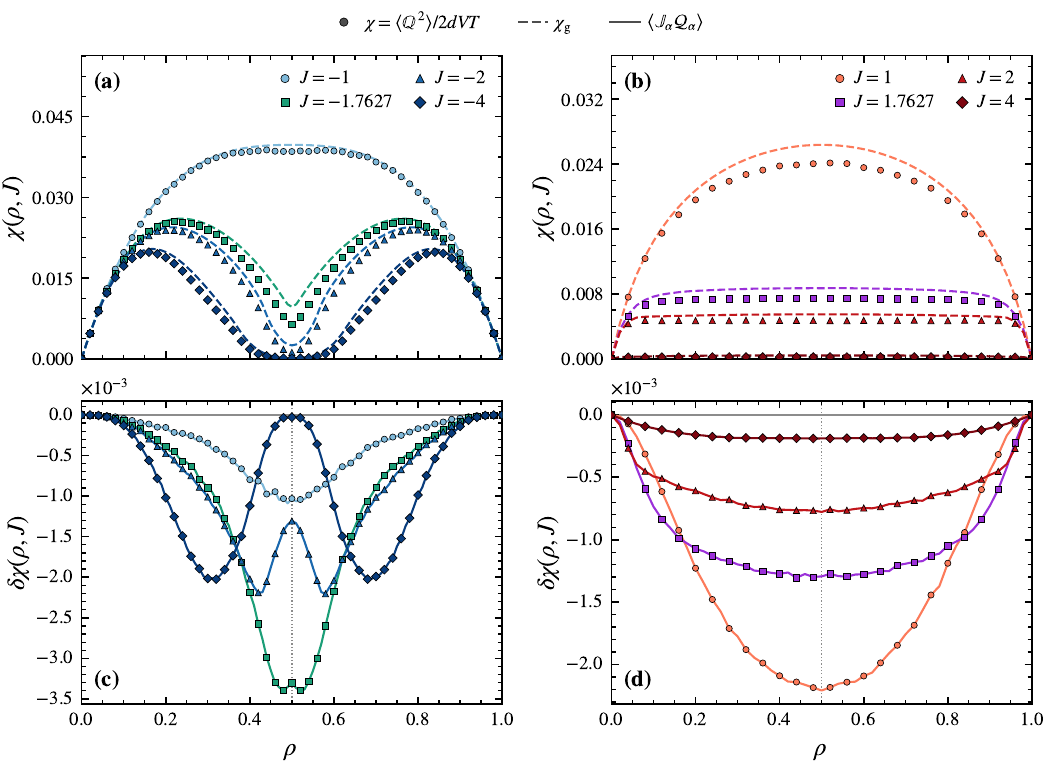}
\caption{\textit{Comparison between the approximate and actual mobility in two dimensions.}
Panels (a) and (b): The scaled variance of space-time-integrated current or the mobility $\chi(\rho,J) = \sum_{\alpha=1}^{d} \langle \mcQ_\alpha^2 \rangle/(2dVT)$
in dimensions $d=2$ is plotted as a function of the global density $\rho$ for repulsive ($J<0$) and attractive ($J>0$) interactions. Panels (c) and (d): the corresponding non-gradient correction $\delta\chi(\rho,J)$ as a function of $\rho$ for $J<0$ and $J>0$. Points are obtained directly from the measured current fluctuations, i.e., $\chi$ in (a), (b) and $\chi-\chig$ in (c), (d). Lines show the decomposition $\chi=\chig+\delta\chi$. Here the gradient contribution $\chig$ is evaluated by calculating the two- and eight-point static density correlations as in \cref{eq:chig_2d} and $\delta\chi$ by calculating the correlation $\langle \mcJ_\alpha \mcqa \rangle$ between the space-integrated diffusion current and the time-integrated particle current, both obtained from simulations (system size $L \times L=128 \times 128$).}
    \label{fig:chi_2d}
\end{figure*}

In \Cref{fig:chi_2d}, we plot, as a function of density, the actual mobility in panels (a) and (b) and the deviation $\delta\chi=\chi-\chig$ in panels (c) and (d) for the two-dimensional Ising lattice gas with repulsive and attractive interactions.
In panels (a) and (b), the dashed lines represent the gradient contribution to the mobility $\chig$, calculated numerically through the two- and eight-point correlations through eq. \eqref{eq:chig_2d}. For repulsive interaction in panel (c), the deviation is non-monotonic, and for strong coupling ($J=-2,-4$) its magnitude is \emph{not} largest at half filling. For attraction (d), the magnitude of the corrections
$|\delta \chi|$ decreases monotonically as $J$ increases.

\section{Discussion}
\label{sec:discussion}

\begin{figure*}
  \centering
  \includegraphics[width=\textwidth]{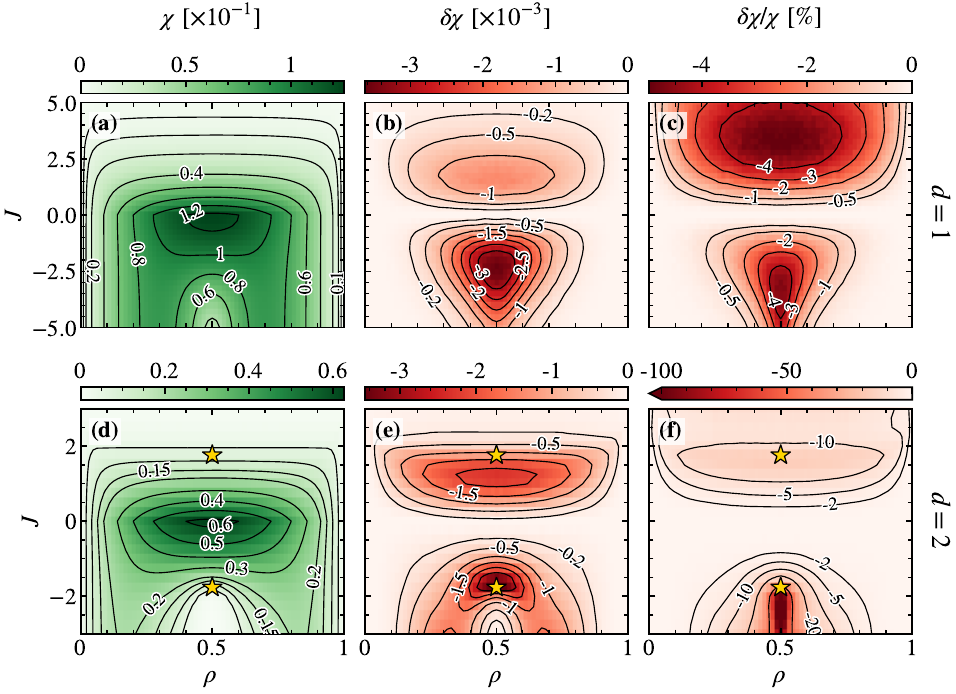}
  \caption{\textit{Mobility and non-gradient correction over the $(\rho,J)$ plane in one and two dimensions.} Top row -- simulation results in one dimension; bottom row -- simulation results in two dimensions. The heatmaps for the actual mobility $\chi= \langle \mcQ_\alpha^2\rangle/(2VT)$ [panels (a) and (d); in units of $10^{-1}$], non-gradient correction $\delta\chi = \langle \mcJ_\alpha \mcq_\alpha\rangle$ [panels (b) and (e); in units of $10^{-3}$] and relative correction $\delta\chi/\chi$ [panels (c) and (f); in percent] are provided for the conserved Ising lattice gas in one dimension (system size $L=1024$) and two dimensions (system size $L\times L=128\times128$). Color bars are shown above each panel; the two rows have different color scales. Solid lines are contours of constant value. 
  Asterisks mark the critical points $\rho=1/2$, $J=\pm 2 \ln(1+\sqrt2) \simeq \pm 1.7627$.}
  \label{fig:chi_rho_J_plane}
\end{figure*}

We finally proceed to a systematic examination of the mobility and the role of its non-gradient contribution across the density–interaction parameter space.
In \Cref{fig:chi_rho_J_plane}, we present heatmaps of the mobility and its non-gradient correction over the entire $(\rho,J)$ plane in both one and two dimensions. The corresponding detailed plots along some selected lines in the $(\rho,J)$ plane are shown in \Cref{fig:chi_1d,fig:chi_2d}, providing a closer view of the variations captured in the heatmaps. 
The figures illustrate how the interactions suppress transport and where the gradient estimate $\chig$ fails.  In both dimensions, $\delta \chi$ vanishes for $J\to0$ and for $\rho\to0,1$. Also, it is significantly large in magnitude near half filling at intermediate $|J|$, with larger values for repulsion than for attraction. In one dimension, the maximum of $|\delta\chi|$ lies at $J\simeq-2.25$ and $\rho=1/2$; in two dimensions, it lies close to the critical points $|J_c| \simeq 2 \ln (1+\sqrt{2}) \simeq 1.7627$ and $\rho\simeq 1/2$.

We discuss below the salient features encoded in \Cref{fig:chi_rho_J_plane} (also  \Cref{fig:chi_1d,fig:chi_2d}). While the non-gradient correction is a small effect (deviations by only a few percents from the gradient contribution) in one dimension, depending on the interaction strength it can become quite significant in two dimensions near the critical points. Several features are common to both dimensions. All heatmaps are symmetric under $\rho \leftrightarrow 1-\rho$, as required by particle--hole symmetry. The mobility is largest at $J=0$, $\rho=1/2$, where the model reduces to the symmetric simple exclusion process (SSEP) with $\chi = \rho(1-\rho)/(2d)$.
The correction satisfies $\delta \chi \leq0$ everywhere. Finally, the non-gradient correction $\delta\chi$ vanishes exactly on the line $J=0$, because the SSEP is a gradient model; so every heatmap for $\delta\chi$ splits into two separate lobes, one for attraction and one for repulsion.

{\it One dimension.}
For attractive interaction ($J>0$), particles form clusters, and a hop must break bonds at a cost of order $e^{-J}$; at $\rho=1/2$, the mobility falls from $\chi=0.070$ at $J=1$ to $0.0068$ at $J=4$ [\Cref{fig:chi_1d}(a)] and $0.0028$ at $J=5$
[\Cref{fig:chi_rho_J_plane}(a)]. For repulsive interaction, the decrease is slower; e.g., $\chi=0.116$ at $J=-1$, $0.050$ at $J=-4$ and $0.034$ at $J=-5$. For strong repulsion, the single maximum at $\rho=1/2$ splits into two maxima at $\rho \approx 0.30$ and $0.70$. This is the approach to the nearest-neighbor-exclusion (NNE) limit of the mobility, \cref{eq:chi_NNE}, which vanishes at $\rho=1/2$, where the alternating arrangement is
jammed, and is largest at $\rho=(1-1/\sqrt2)\approx0.293$, where $\chi = (3-2\sqrt2)/2 \simeq0.0858$. At $J=-10$, the simulated mobility has already reached the NNE limit: Its maximum is $\chi=0.0859$ at $\rho\simeq0.29$, and at half filling $\chi=0.0031$ [\Cref{fig:chi_1d}(a)]. In the same panel, the measured actual mobility $\chi$ (symbols) lies below the gradient estimate $\chig$ (lines) for every $J$, the gap being largest at intermediate $|J|$ near half filling. Since there is no phase transition in one dimension, all contours are smooth.
The non-gradient correction [Figs. \ref{fig:chi_1d}(a), (b) and \ref{fig:chi_rho_J_plane}(b)] is strongest in the repulsive lobe, $\delta \chi \approx -3.6 \times 10^{-3}$ at $J\approx-2.25$ and $\rho=1/2$, and weaker in the attractive lobe, $\delta \chi \approx-1.5\times10^{-3}$ at $J\approx1.5$ and $\rho\approx0.44$. As $J\to-\infty$, the dynamics becomes the NNE (gradient) model and $\delta \chi \to  0$. The repulsive lobe is therefore closed on both
sides, by $J=0$ and by $J\to-\infty$, and its largest magnitude lies at intermediate repulsion, where
hops are neither free nor blocked. The attractive lobe also closes for strong attraction: Non-gradient correction $\delta \chi \approx -1.4\times10^{-3}$ at $J=2$ and $-3.2\times10^{-4}$ at $J=4$ [\Cref{fig:chi_1d}(c)]. Over the whole plane $|\delta \chi|/\chi \lesssim 5\%$
[\Cref{fig:chi_rho_J_plane}(c)], with the largest relative values for strong attraction (near $J \simeq3$) and strong repulsion ($J\simeq-3$): In one dimension, the gradient contribution to the mobility, obtained from the exact two- and four-point correlations, is already a very good approximation.

{\it Two dimensions.}
The mobility in two dimensions decreases much faster upon increasing attraction, because each particle has more bonds to break: At $\rho=1/2$, the mobility $\chi$ falls from $0.02398$ at $J=1$  to $0.00739$ at $J_c$ and $0.00472$ at $J=2$ [\Cref{fig:chi_2d}(b)]. 
Above $J_c$, the system separates into gas and liquid phases, and inside the coexistence region $\chi$ is nearly independent of $\rho$. 
For repulsive interaction, the mobility
$\chi$ collapses inside the checkerboard phase: $\chi \approx 0.00117$ at $J=-2$  and $\chi \approx 7\times10^{-5}$ at
$J=-4$ for $\rho=1/2$ [\Cref{fig:chi_2d}(a)], because a hop in the ordered phase creates a costly defect pair. The largest mobility then occurs in the disordered fluid phase. This is the two-dimensional analogue of the one-dimensional jamming at $\rho=1/2$, but here it is caused by a true phase transition. The non-gradient correction
[Figs. \ref{fig:chi_2d}(c) and \ref{fig:chi_rho_J_plane}(e)] reaches its largest magnitude, $|\delta\chi|=3.46\times10^{-3}$, at $J=-J_c$, $\rho\approx 0.484$. Near the critical point, the current fluctuations are
collective and long-lived, and the gradient assumption fails in this regime. Inside the checkerboard phase, $|\delta\chi|$ itself decreases, but its size relative to $\chi$ keeps growing (\cref{tab:rel}).
Physically, the reason for this deviation is that most hops in the ordered phase create a defect that immediately hops back: Such hops count in the gradient estimate of the mobility $\chig$, but carry no net current, and $\delta \chi$ removes this contribution arising due to the ``back-and-forth'' rattling motion.
For stronger repulsive strength, the largest (absolute) deviation $|\delta\chi|$ appears in the disordered fluid phase. The attractive lobe is weaker, with a maximum $|\delta\chi|\approx 2.31\times10^{-3}$ ($13\%$ of $\chi$) at $J=1.25$, $\rho=1/2$, and $1.29\times10^{-3}$ ($18\%$ of $\chi$) at $+J_c$; unlike the repulsive lobe, its maximum does not lie at the critical point [\Cref{fig:chi_2d}(d) and \Cref{fig:chi_rho_J_plane}(e)]. 
Also, the absolute magnitude of the deviation $\delta\chi$ is similar in the two dimensions, but, compared to one dimension, the relative correction grows in two dimensions, especially near the repulsive critical point and inside the checkerboard phase, where the systems are strongly interacting.

\begin{table}
  \centering
  \caption{Measured mobility $\chi$, non-gradient correction $\delta\chi$ and its size relative to the mobility, $|\delta\chi|/\chi$, at $\rho=1/2$ from simulations (data of \Cref{fig:chi_1d,fig:chi_2d,fig:chi_rho_J_plane}).}
  \label{tab:rel}
  \begin{tabular}{rcccccc}
    \toprule
        & \multicolumn{3}{c}{$d=1$} & \multicolumn{3}{c}{$d=2$} \\
    \cmidrule(lr){2-4}\cmidrule(lr){5-7}
    $J$ & $\chi$ & $10^{3}\,\delta\chi$ & $|\delta\chi|/\chi$
        & $\chi$ & $10^{3}\delta\chi$ & $|\delta\chi|/\chi$ \\
    \midrule
    $-2$   & $0.09485$      & $-3.49$ & $0.037$
           & $0.00117$     & $-1.31$ & $1.12^{\,a}$ \\
    $-J_c$ & ---                 & ---           & ---
           & $0.00635$     & $-3.30$ & $0.52$ \\
    $-1$   & 0.11536                 & $-1.82$           & 0.016
           & $0.03851$      & $-1.03$ & $0.027$ \\
    $1$    & $0.07020$      & $-1.16$ & $0.017$
           & $0.02398$      & $-2.21$ & $0.092$ \\
    $+J_c$ & ---                 & ---           & ---
           & $0.00739$     & $-1.29$ & $0.18$ \\
    $2$    & $0.03487$      & $-1.35$ & $0.039$
           & $0.00472$     & $-0.78$ & $0.16^{\,b}$ \\
    \bottomrule
  \end{tabular}

  \smallskip
  {\footnotesize $^a$\,Inside the checkerboard phase; $^b$\,inside the coexistence region.}
\end{table}

Therefore, the validity of the gradient approximation depends on both dimension and interaction strength. The gradient contribution to the mobility
$\chig$, which requires only static correlations of up to $4d$ neighboring sites, is accurate to a few percent in one dimension. But, in two dimensions, it provides a good estimate only in the moderately interacting disordered region. Non-gradient effects follow collective behavior: The correction $\delta \chi$ is largest where correlations are long-ranged, i.e., at the repulsive critical point $J\simeq-J_c$ in absolute terms and inside the checkerboard phase in relative terms; it vanishes in the gradient limits; $J=0$ (SSEP) and, in one dimension, $J\to-\infty$ (model with NNE). Notably, the regions for repulsive and attractive interactions are not symmetric: In both dimensions, the repulsive lobe is stronger, because repulsion produces alternating structures in which back-and-forth hops are frequent, and these hops carry the negative correlations for the current. Through the Einstein relation, $D=\chi/\sigma^2$, with $\sigma^2$ being the compressibility, the same suppression carries over to the bulk-diffusion coefficient $D$, so that, in two dimensions, a gradient-type estimate of $D$ would also overestimate transport substantially near and inside the checkerboard phase: $D_{\rm g}=\chig/\sigma^2$ exceeds $D$ by the factor $\chig/\chi$.

\section{Summary and concluding remarks}
\label{sec:summary}


In the present work, we investigate current fluctuations in Ising lattice gases evolving under conserved (Kawasaki) dynamics \cite{Kawasaki1966May, Metropolis1953}. Exploiting the properties of these fluctuations, we have calculated the density- and interaction-strength-dependent transport coefficients, namely, the mobility and the bulk-diffusion coefficient. Our primary objective has been to quantify the extent to which these transport coefficients of a non-gradient model like the conserved Ising lattice gases deviate from their gradient estimates, and to identify the microscopic correlations underlying these deviations. To this end, we have derived an exact identity that decomposes the variance of the time-integrated total current into two physically distinct contributions. The first and dominant contribution, which we identify with the approximate mobility $\chig$, originates from the fluctuations of individual local hopping events. An important feature of this contribution is that it can be calculated from a purely static quantity and can be expressed entirely in terms of equal-time density correlations providing a direct connection between current fluctuations and static density correlations. In one dimension, exploiting the exact solvability of the Ising lattice gases, we calculate the relevant density correlations and obtain exactly, within the gradient approximation, a closed-form expression of the  mobility $\chig$, which compares quite well with the actual mobility obtained from simulations.

The second contribution, $\delta\chi$, to the mobility has a dynamical origin and can be expressed exactly as a dynamic correlation function (involving density and current) in the spirit of the Green–Kubo relations \cite{Green1954,Kubo1957}. It arises because the hopping rate across a bond depends on the occupations of its neighboring sites, rendering the dynamics non-gradient; consequently, the diffusion current summed over the entire system, $\mcJ$, cannot be expressed as a discrete gradient and does not vanish. We find that the non-gradient correction $\delta\chi$ is non-positive, implying that the true mobility is always bounded from above by the gradient estimate $\chig$~\cite{Spohn1991, Varadhan1993}. Interestingly, the spatial structure of $\mcJ$ also determines the order of the dynamical correlations entering this correction. In one dimension, $\mcJ$ depends on the occupations of four sites surrounding each bond, whereas in two dimensions it involves eight sites. Consequently, $\delta\chi$ is governed by eight-point dynamical correlations in one dimension and sixteen-point dynamical correlations in two dimensions. This highlights a fundamental limitation of gradient estimates: Although they capture the leading contribution $\chig$ through static correlations of relatively lower order, they do not account for the higher-order dynamical correlations responsible for the non-gradient correction in a strongly-interacting regime.

Simulations confirm the exact identity -- a Green-Kubo-type relation -- connecting the non-gradient correction $\delta\chi$ to the time-integrated dynamical current correlation for both attractive and repulsive interactions in one and two dimensions. The correction vanishes in the limits of zero and full occupancy, as well as for $J=0$, and attains its largest magnitude around half filling at intermediate interaction strengths. In two dimensions, its maximum occurs at the repulsive critical point. Interestingly, in the limit of infinitely strong repulsion, corresponding to nearest-neighbor exclusion, the dynamics becomes gradient and the correction vanishes identically. 
In this limit, we obtain exact expressions for both the transport coefficients in terms of the next-nearest-neighbor density correlation. This complements the result of Ref. \cite{Krapivsky2013Jun}, where the bulk-diffusion coefficient, but not the mobility, was directly calculated for the model with nearest-neighbor exclusion.
Exact results for the dynamical correlations governing $\delta\chi$ are quite challenging even in one dimension. In two dimensions, moreover, exact expressions for the static correlations at arbitrary densities and temperatures are also lacking \cite{Onsager1944Feb,LeeYang1952}. We therefore evaluate non-gradient correction $\delta \chi$ numerically by estimating the time integral of the current-current correlation function. Since the system is in equilibrium, the bulk-diffusion coefficient is then obtained from the mobility from the Einstein relation \cite{katz1984nonequilibrium, KipnisLandim1999}.

Our analysis also leads to several interesting predictions for the transport coefficients of one-dimensional Ising lattice gases with conserved dynamics. We find that, at the critical point ($\rho=1/2$ and $J \to \pm \infty$), the mobility vanishes for both attractive and repulsive interactions, although its decay is faster in the attractive case. Remarkably, the bulk-diffusion coefficient also vanishes at the critical point for attractive interactions, leading to a dynamical exponent $z=5$. In contrast, it remains finite for repulsive interactions, corresponding to diffusive dynamics with $z=2$.
The estimation of dynamical exponents in one-dimensional Ising models with conserved dynamics has a somewhat controversial history. Our findings are consistent with some of the earlier studies that investigated the low-temperature dynamical scaling of one-dimensional Ising lattice gases using numerical simulations and domain-wall arguments. In particular, our result for repulsive interactions agrees with the reported diffusive scaling \cite{Grynberg2010Nov}, while the $z=5$ behavior \cite{Cordery1981Nov, Cornell1991Dec} for attractive interactions is derived here from the vanishing of the bulk-diffusion coefficient in the vicinity of the critical points.






Overall, our study provides a microscopic approach for systematically characterizing transport and fluctuation properties in non-gradient interacting-particle systems, which arise naturally in a broad range of contexts, from active matter \cite{Dandekar2020Dec} to glassy dynamics \cite{Toninelli2005Jul}. We show that deviations of the transport coefficients from their gradient estimates are governed by higher-order correlations arising from the dependence of microscopic hopping rates on the local particle configuration. More importantly, we develop a quantitative framework that expresses both the transport coefficients and their corrections to the gradient estimates in terms of static and dynamical correlation functions. This establishes a direct route to determining transport properties from correlation measurements in the homogeneous steady state of a system with periodic boundary conditions, without the need to impose density gradients or external driving fields. Conventionally, transport coefficients are determined through several complementary methods, including (i) measuring the ratio of the current to an applied biasing field in the zero-bias limit \cite{katz1983phase, Dandekar2020Dec}, (ii) studying the relaxation of long-wavelength density perturbations \cite{BinderLandau1980}, and (iii) measuring the current induced by a small density gradient imposed across the system boundaries \cite{Arita2014Nov}. While each of the above approaches has its own advantages and limitations \cite{katz1984nonequilibrium}, the present method of extracting the mobility directly from steady-state current fluctuations in a periodic system through a ``single time-trajectory'' measurement has not been exploited much in the literature \cite{Chakraborty2024Apr}, particularly in the context of non-gradient models. Our results demonstrate the utility of this method and provide a basis for extending it to a broader class of interacting systems.

\begin{acknowledgments}
We thank Deepak Dhar for useful discussions. The work of A.H. is supported by the Young Scientist Training (YST) Programme at APCTP through the Science and Technology Promotion Fund and the Lottery Fund of the Korean Government, as well as by the local governments of Gyeongsangbuk-do Province and Pohang City.
\end{acknowledgments}

\section*{Data availability}

The data that support the findings of this study are included within the article. Additional data are available from the corresponding author upon reasonable request.
\appendix
\setcounter{figure}{0}                           
\renewcommand{\thefigure}{S\arabic{figure}}      
\renewcommand{\theHfigure}{S\arabic{figure}}     

\section{Static multi-point correlations in one dimension}
\label{sec:correl_1d}

In this section, we calculate various multi-point correlation functions in the one-dimensional Ising lattice gas using a transfer-matrix method. We briefly outline below the calculation scheme used to derive the leading contribution to the mobility $\chig$ in the main text.

All quantities are first computed in the grand-canonical ensemble as a function
of the chemical potential $\mu$ and the interaction strength $J$. Eliminating $\mu$ in favour of
the density then gives the canonical correlations as functions of $\rho$. In the
grand-canonical ensemble, the energy of the Ising lattice gas with
nearest-neighbour interaction is
\begin{align}
    E(\{\eta_i\}) = -J \sum_{\la ij \ra} \eta_i \eta_j - \mu \sum_i \eta_i,
\end{align}
where $\la ij \ra$ denotes nearest-neighbour pairs. The case $J>0$ ($J<0$) corresponds
to an attractive (repulsive), i.e.\ ferromagnetic (antiferromagnetic),
interaction. For a periodic chain of $L$ sites ($\eta_{L+1}\equiv\eta_1$), we write the
energy in the symmetric form
\begin{align}
    E = -\sum_{i=1}^{L} \le[ J\eta_i \eta_{i+1} + \frac{\mu}{2} \le( \eta_i + \eta_{i+1} \ri) \ri].
\end{align}
As we use $k_{\rm B}T=1$ throughout, we vary $J$ and $\mu$ (or, equivalently, $\rho$).

\subsection{Transfer matrix}
The partition function factorises into a product of bond weights,
\begin{align}
    \mathcal{Z} &= \sum_{\{\eta_i\}} \prod_{i=1}^{L} \exp \left[ J \eta_i \eta_{i+1} +\frac{\mu}{2} (\eta_i+\eta_{i+1}) \right] \notag\\
                &= \mathrm{Tr} \le[ \mathbf{T}^L \ri]=\lambda_+^L+\lambda_-^L,
\end{align}
where the symmetric transfer matrix can be constructed as
\begin{equation}\label{eq:transfer_m}
    \mathbf{T}\equiv  \begin{pmatrix}
        T_{11} & T_{10} \\
        T_{01} & T_{00}
    \end{pmatrix}
    =
    \begin{pmatrix}
        e^{J + \mu} & e^{{\mu}/{2}} \\
        e^{{\mu}/{2}} & 1
    \end{pmatrix},
\end{equation}
whose eigenvalues are
\begin{equation}\label{eq:lambda_pm}
\begin{split}
    \lambda_{\pm} = e^{(J+\mu)/2} \biggl[ &\cosh \left( \frac{J+\mu}{2} \right) \\
    &\pm \sqrt{e^{-J} + \sinh^2 \left( \frac{J+\mu}{2} \right) }\,\biggr].
\end{split}
\end{equation}
Since $\lambda_+>|\lambda_-|$ for all finite $J$ and $\mu$,
$\mathcal Z\to\lambda_+^L$ for $L\to\infty$. We diagonalise
$\mathbf T=\mathbf O\mathbf \Lambda_T\mathbf O^{\mathsf T}$, with
$\mathbf \Lambda_T=\mathrm{diag}(\lambda_+,\lambda_-)$ and the rotation matrix
\begin{equation}
  \mathbf O=\begin{pmatrix}\cos\theta & -\sin\theta\\ \sin\theta & \cos\theta\end{pmatrix},  
\end{equation}
with 
\begin{align}\label{eq:tan}
    \tan 2\theta=\frac{2e^{\mu/2}}{e^{J+\mu}-1},
\end{align}
so that the eigenvectors are $\mathbf v_+=(\cos\theta,\sin\theta)^{\mathsf T}$ and
$\mathbf v_-=(-\sin\theta,\cos\theta)^{\mathsf T}$.

\subsection{Density}

Occupied and empty sites are represented by the diagonal projectors
\begin{equation}
    \boldsymbol{\eta} =
    \begin{pmatrix} 1 & 0 \\ 0 & 0 \end{pmatrix},
    \qquad
    \tilde{\boldsymbol\eta}=\mathbb I-\boldsymbol{\eta}=
    \begin{pmatrix} 0 & 0 \\ 0 & 1 \end{pmatrix}.
\end{equation}
The density is then
\begin{align}
    \rho(\mu,J) &= \frac{1}{\mathcal{Z}} \mathrm{Tr} \le[ \boldsymbol{\eta}\mathbf{T}^L \ri]
    = \frac{\cos^2\theta \lambda_{+}^L + \sin^2\theta \lambda_{-}^L}{\lambda_+^L+\lambda_-^L} \notag\\
    &\xrightarrow{L\to\infty} \cos^2\theta ,
\end{align}
which can be written explicitly in terms of $J$ and $\mu$ by using \cref{eq:tan}, as
\begin{equation}
\label{eq:rho_mu_app}
    \rho(\mu,J) = \half \le[ 1 + \frac{e^{J/2}\sinh \left( \frac{J+\mu}{2} \right) }{\sqrt{1+e^{J} \sinh^2 \left( \frac{J+\mu}{2} \right)}}\ri].
\end{equation}
This relation can be inverted to give the chemical potential at fixed density,
\begin{equation}\label{eq:mu_rho}
  \sinh\!\left(\frac{J+\mu}{2}\right)=\frac{(2\rho-1) e^{-J/2}}{2\sqrt{\rho(1-\rho)}} .
\end{equation}
Half filling, $\rho=\tfrac12$, corresponds to $\mu=-J$.

\subsection{Density correlation function and compressibility}
On a ring of $L$ sites, the density correlation can be expressed as
\begin{align}
    \langle\eta_0\eta_r\rangle=\frac{1}{\mathcal Z} \mathrm{Tr}\big[\boldsymbol\eta \mathbf T^{r} \boldsymbol\eta \mathbf T^{L-r}\big]
\end{align}
By inserting $\mathbf T^{r}=\lambda_+^r\mathbf v_+\mathbf v_+^{\mathsf T}+\lambda_-^r\mathbf v_-\mathbf v_-^{\mathsf T}$
between the two projectors gives
\begin{equation}\label{eq:n0nr}
\begin{split}
  \la\eta_0\eta_r\ra-\rho^2&=\cos^2\theta \sin^2\theta\le(\frac{\lambda_-}{\lambda_+}\ri)^{|r|}\\
  &=\rho(1-\rho)\le(\frac{\lambda_-}{\lambda_+}\ri)^{|r|}.
\end{split}
\end{equation}
Putting the case $r=1$ in \cref{eq:n0nr}, we have
\begin{align}\label{eq:C11}
    \la\eta_0\eta_1\ra-\rho^2=C^{11}-\rho^2=\rho(1-\rho)(1-\kappa),
\end{align}
where we define
\begin{equation}\label{eq:R_lambda}
  \frac{\lambda_-}{\lambda_+}=1-\kappa.
\end{equation}
The spatial correlations as in \cref{eq:n0nr} is positive for attraction ($\kappa<1$) and alternate in sign for repulsion ($\kappa > 1$). Summing over $r$
gives the scaled number variance,
\begin{equation}
\begin{split}
  \sigma^2(\rho)&=\sum_{r=-\infty}^{\infty}\le[\la\eta_0\eta_r\ra-\rho^2\ri] \\
  &=\rho(1-\rho) \frac{\lambda_++\lambda_-}{\lambda_+-\lambda_-}
  =\rho(1-\rho) \frac{2-\kappa}{\kappa},
\end{split}
\end{equation}
which is \cref{eq:sigma2_1d}.

\subsection{Nearest-neighbor correlations}

The nearest-neighbour correlation functions can be evaluated using the standard transfer-matrix formalism, in which local occupation operators are inserted between successive transfer matrices \cite{Baxter1982, Yeomans1992}. In particular, exploiting the normalization of the pair probabilities and the structure of the nearest-neighbour Boltzmann weights, we obtain a closed relation for the nearest-neighbour correlation function.
%
Using \cref{eq:C11}, we can write
\begin{equation}\label{eq:c10}
  C^{10}\equiv\la \eta_i \teta_{i+1}\ra
  = \rho-C^{11}= \rho(1-\rho)\kappa.
\end{equation}
The quantity $\kappa$ is related to the ratio of the eigen values, which is in general function of chemical potential $\mu$ and $J$, and can be written in terms of $\rho$ and $J$.
The two-point density correlation function can be expressed as  $C^{11}=\la\eta_i\eta_{i+1}\ra=\cos^2\theta T_{11}/\lambda_+$
and $C^{00}=\la\teta_i\teta_{i+1}\ra=\sin^2\theta T_{00}/\lambda_+$. These three
correlations are not independent and, since $\eta_i+\teta_i=1$, we have
\begin{equation}\label{eq:pair_sum}
  C^{11}=\rho-C^{10},\qquad C^{00}=1-\rho-C^{10},
\end{equation}
and
\begin{equation}\label{eq:pair_ratio}
  \frac{C^{11} C^{00}}{(C^{10})^2} = e^{J}.
\end{equation}
Now, inserting \cref{eq:pair_sum} into \cref{eq:pair_ratio} and using $C^{10}=\rho(1-\rho)\kappa$, we obtain $(e^{J}-1) \rho(1-\rho) \kappa^2 + \kappa -1 = 0,$ leading to the expression,
\begin{align}
    \kappa(\rho, J) &= \frac{\sqrt{1+4(e^J-1)\rho(1-\rho
    )}-1}{2(e^J-1)\rho(1-\rho
    )} \notag\\
    &=\frac{2}{1+\sqrt{1+4\rho(1-\rho)(e^J-1)} }.
\end{align}
For example, when $J=0$, we have $\kappa=1$ and the SSEP density correlation $\langle \eta_i\teta_{i+1}\rangle = \rho(1-\rho)$.

\subsection{Four-point correlations}

The four-point correlation that appears in the gradient estimate of the mobility, $\chig$, can be written as
\begin{align}
  C^{1100}&= \la \eta_{i-1}\eta_{i}\teta_{i+1}\teta_{i+2} \ra \notag\\
  &=\frac{1}{\mathcal{Z}}\text{Tr}[\bseta\mathbf{T}\bseta \mathbf{T}\bsteta \mathbf{T}\bsteta \mathbf{T}^{L-3}] \label{eq:C1100_app}\\
  &\xrightarrow{L \to \infty} \rho (1-\rho)
    \le[1 - \rho \le( 1 - \frac{\lambda_{-}}{\lambda_{+}} \ri)\ri] \notag\\
  &\qquad\times\le[\frac{\lambda_{-}}{\lambda_{+}} + \rho \le( 1 - \frac{\lambda_{-}}{\lambda_{+}} \ri)\ri]\le[ 1 - \frac{\lambda_{-}}{\lambda_{+}}\ri]\notag \\
            &= \rho(1-\rho)\kappa(1-\rho \kappa)\bigl[1-(1-\rho)\kappa\bigr].
\end{align}
Similarly, we obtain
\begin{align}
    C^{1010} = \frac{1}{\mathcal{Z}}\text{Tr}[\bseta\mathbf{T}\bsteta \mathbf{T}\bseta \mathbf{T}\bsteta \mathbf{T}^{L-3}]= \rho^2(1-\rho)^2\kappa^3. \label{eq:C1010_app}
\end{align}
Note that, from the reflection symmetry, the other four-point correlations can be obtained as $C^{1100}=C^{0011}$ and $C^{1010}=C^{0101}$ required in the expression of $\chig$.


\begin{figure*}
    \centering
    \includegraphics[width=\textwidth]{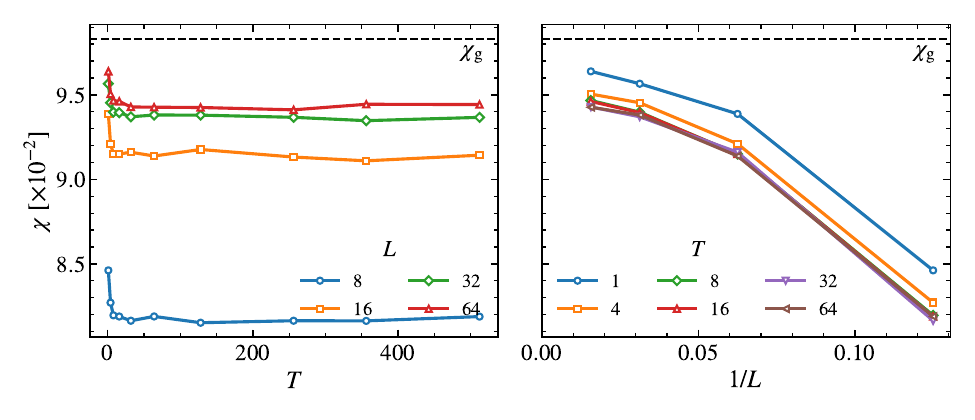}
    \caption{\textit{Finite-size effects in the Ising model in one dimension.} The scaled variance of the space-time-integrated current, $\chi(L, T)=\langle \mcQ^2 \rangle / 2LT$, in the one-dimensional Ising lattice gas is plotted as a function of (a) time $T$ for several $L$ and (b) inverse system size $1/L$ for different times $T$; we take the point $(J = -2, \rho = 0.5)$ in the parameter space. The dashed line is the gradient estimate to the mobility $\chi_g$ [see \cref{eq:chig_1d_closed}]. }
    \label{fig:finite_size_1d}
\end{figure*}

\begin{figure*}
    \centering
    \includegraphics[width=\textwidth]{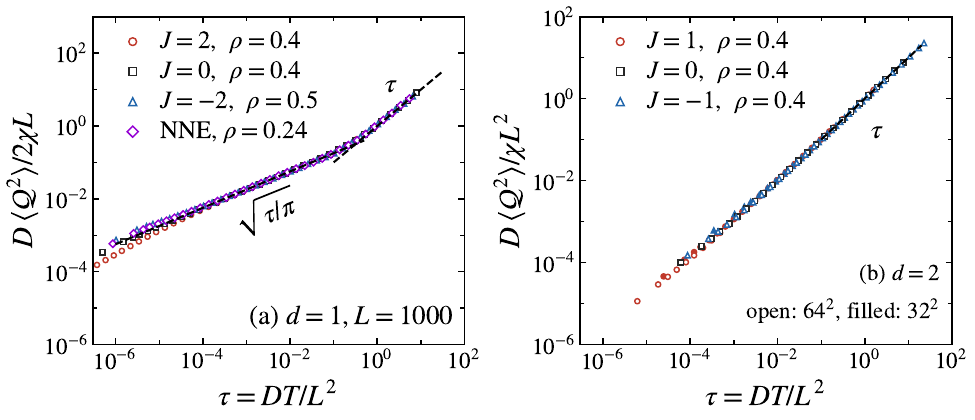}
    \caption{ {\it Bond-current fluctuations in the conserved Ising lattice gas.} The scaled equilibrium variance of the time-integrated bond current, $\langle\mcq^2(T)\rangle$, in a time window $T$ is plotted as a function of time $T$ for the Ising lattice gas at several interaction strengths $J$: Panel (a) -- one dimension and panel (b) -- two dimensions. At long times, the curves approach the black dashed lines, $2\chi T/L$ in one dimension and $\chi T$ in two dimensions, where $\chi(\rho,J)$ is the actual mobility. In panel (a), the red lines show a subdiffusive behavior $\langle \mcq^2(T) \rangle \propto T^{1/2}$ at intermediate (but, large) times. In simulations, we take system size $L=1000$ (dimension $d=1$) and $32 \times 32$ and $64\times 64$ (dimension $d=2$).}
    \label{fig:current_fluc}
\end{figure*}

\section{Special case: Model with nearest-neighbor exclusion ($J \to - \infty$)}
\label{app:nne}

{\it Equilibrium density correlation function.} Consider $N$ particles on a ring of $L$ sites with nearest-neighbour exclusion, $\rho=N/L<\frac12$.  In equilibrium, all allowed configurations are then equally likely. Since every particle is followed by at least one hole, an allowed configuration is specified by distributing the $L-2N$ \emph{extra} holes among the $N$ gaps between consecutive particles. The number of ways to distribute $n$ indistinguishable holes among $g$ gaps is
\begin{equation}
  \Omega(n,g)=\binom{n+g-1}{n}=\frac{(n+g-1)!}{n! (g-1)!}.
\end{equation}
To compute $\la\eta_0\eta_r\ra$, we fix a particle at site $0$ and require a particle at site $r$, with $i$ particles in between. The $i+1$ gaps between the two particles contain $r-2(i+1)$ extra holes, and the remaining $N-(i+1)$ gaps contain the rest. Hence, we obtain the correlation function $c(r) = \la\eta_0\eta_r\ra - \rho^2$ as given below:
\begin{equation}\label{eq:cr_1dNNE}
\begin{split}
    c(r) = {}&\frac{\rho}{\Omega(L - 2N,  N)} \sum_{i = 0}^{i_{\max}}\Omega\bigl(r - 2(i + 1),  i + 1\bigr) \\
    &\times \Omega\bigl(L - 2N - r + 2(i + 1),  N - (i + 1)\bigr) - \rho^2,
\end{split}
\end{equation}
with $i_{\max} = \lfloor (r - 2)/2 \rfloor$; notably, terms with a negative first argument of $\Omega$ are zero, so that the remaining particles fit into the rest of the ring. We have checked \cref{eq:cr_1dNNE} against exact enumeration of all configurations on small rings. For $L\to\infty$ at fixed $\rho$, the gaps become independent with a geometric distribution, ${\rm Prob.}[\text{gap of exactly one hole}]=\rho/(1-\rho)$, and then \cref{eq:cr_1dNNE} reduces to \cref{eq:cr_nne_inf}. In particular, we have
\begin{align}
\la\eta_0\eta_2\ra =\frac{\rho^2}{(1-\rho)}.
\end{align}

\section{Finite-size analysis}
\label{app:finite_size}

Here, we perform a finite-size analysis for the mobility in the Ising lattice gas in one dimension. In simulations on a ring of $L$ sites with a time window $T$, the mobility is estimated as
\begin{align}
    \chi(L, T,\rho, J) \simeq \frac{\la\mcQ^2\ra}{2LT},
\end{align}
which should converge to the actual mobility as measurement time goes to infinity in the thermodynamic limit.
Fig. \ref{fig:finite_size_1d} shows $\chi(L,T)$ at $\rho=1/2$ and $J=-2$ as a function of $T$ for several system sizes, and as a function of $1/L$ for several observation times. For all $L$ and $T$, the measured mobility remains below the gradient estimate of the mobility, $\chig$, implying that, for long times and large system sizes, $\chig$ overestimates the actual mobility, providing an upper bound \cite{Spohn1991, Varadhan1997Dec}. As a function of the measurement time $T$, the mobility saturates rather quickly, within about $16$ Monte Carlo time steps. For a fixed $T$, it increases with $L$ and but approaches quite rapidly to a value that again lies slightly below the gradient estimate $\chig$.

\section{Bond current fluctuations}


As an independent characterization of the mobility, we examine the temporal growth of the variance of the time-integrated current through a single bond in the steady state. Figure~\ref{fig:current_fluc} shows $\langle \mathcal{Q}^2(T)\rangle_c = \langle \mathcal{Q}^2(T)\rangle - \langle {\cal Q}(T) \rangle^2 = \langle \mathcal{Q}^2(T)\rangle$ as a function of the observation time $T$, where $\mathcal{Q}(T)$ denotes the time-integrated current through a bond  over the time interval $[0,T]$; in periodic system, the average current $\langle {\cal Q}(T)\rangle=0$ is zero, but the variance of the current can have a nontrivial behavior. The growth of this variance exhibits distinct behaviors in one and two dimensions. In one dimension, particle conservation constrains the integrated currents through different bonds to become identical, up to bounded contributions, at long times. Consequently, the long-time variance of the current through a single bond is given by  $\langle \mathcal{Q}^2(T)\rangle \simeq 2\chi T/L$; at intermediate times, however, the variance grows sublinearly as $\langle \mathcal{Q}^2(T)\rangle\propto T^{1/2}$. In contrast, in two dimensions, circulating current modes are not constrained by particle conservation and can contribute independently to the local bond current. As a result, the single-bond current variance grows linearly with time at long times, with $\langle \mathcal{Q}^2(T)\rangle\sim \chi T$.

\bibliography{reference}
\end{document}